\documentclass[sigconf,10pt,nonacm]{acmart}

\usepackage{amsmath,amsfonts}
\usepackage[T1]{fontenc}
\usepackage[utf8]{inputenc}
\usepackage{upquote}
\usepackage{graphicx,grffile}
\usepackage{algorithm, algpseudocode}
\usepackage{multirow}
\usepackage{multicol}
\usepackage{xspace}
\usepackage{tabularx}
\usepackage{ragged2e}
\usepackage{booktabs}
\usepackage{paralist}
\usepackage[american]{babel}
\usepackage[shortlabels]{enumitem}
\usepackage{courier,color,wrapfig}
\usepackage{balance}
\usepackage{enumitem}
\usepackage{epstopdf}
\usepackage{booktabs}
\usepackage{url}
\usepackage{pifont}
\usepackage{tikz}
\usepackage{mathtools}
\usepackage[normalem]{ulem}
\usepackage{etoolbox}
\usepackage{ifthen}
\usepackage[textsize=tiny]{todonotes}
\usepackage{tikz}
\usetikzlibrary[calc,intersections,through,backgrounds,arrows,positioning,decorations.pathmorphing,fit]
\usepackage{caption}

\usepackage{subcaption}
\usepackage{xcolor}
\usepackage{siunitx}
\usepackage[printonlyused]{acronym}

\input{preamble/0_config}

\newcommand{\sysname}{\textsc{ChirpV2X}\xspace}  %

\DeclareMathDelimiter{(}{\mathopen} {operators}{"28}{largesymbols}{"00}
\DeclareMathDelimiter{)}{\mathclose}{operators}{"29}{largesymbols}{"01}

\newcommand{\ie}{\textit{i.e.,}\xspace}
\newcommand{\eg}{\textit{e.g.,}\xspace}

\newcommand{\tabref}[1]{Table~\ref{#1}}

\acrodef{ISAC}{integrated sensing and communication}
\acrodef{mmWave}{millimeter wave}
\acrodef{FMCW}{frequency-modulated continuous-wave}
\acrodef{FSK}{frequency shift keying}
\acrodef{PSK}{phase shift keying}
\acrodef{IF}{intermediate frequency}
\acrodef{PPS}{pulse-per-second}
\acrodef{AOD}{angle of departure}
\acrodef{LO}{local oscillator}
\acrodef{PLL}{phase-locked loop}
\acrodef{ppm}{parts per million}
\acrodef{C-V2X}{cellular vehicle-to-everything communication}
\acrodef{DSRC}{dedicated short-range communication}
\acrodef{GNSS}{global navigation satellite system}
\acrodef{PNT}{positioning, navigation and timing}
\acrodef{CP}{cooperative perception}
\acrodef{RSU}{road-side unit}
\acrodef{ITS}{intelligent transportation system}
\acrodef{FFT}{fast fourier transform}
\acrodef{OFDM}{orthogonal frequency-division multiplexing}
\acrodef{SDR}{software-defined radio}
\acrodef{COTS}{commercial off-the-shelf}
\acrodef{OTA}{over-the-air}
\acrodef{SPS}{semi-persistent scheduling}
\acrodef{SER}{symbol error rate}
\acrodef{SNR}{signal-to-noise ratio}
\acrodef{MAE}{mean absolute error}
\acrodef{RMSE}{root mean square error}
\acrodef{API}{application programming interface}
\acrodef{LUT}{look-up table}
\acrodef{MAP}{maximum a posteriori}
\acrodef{CFAR}{constant false alarm rate}
\acrodef{V2V}{vehicle-to-vehicle communication}
\acrodef{V2X}{vehicle-to-everything communication}
\acrodef{RX}{receiver}
\acrodef{TX}{transmitter}

\setcopyright{none}
\renewcommand\footnotetextcopyrightpermission[1]{}
\acmConference[MobiSys '27]{The 25th Annual International Conference on Mobile Systems, Applications and Services}{June 21--25, 2027}{Ho Chi Minh City, Vietnam}
\acmYear{2027}

\begin{document}

\title[\sysname: ISAC with Commodity Automotive Radars]{\sysname: Integrated Sensing and Communication \texorpdfstring{\raisebox{0pt}[\height][0pt]{(ISAC)}}{(ISAC)} with \texorpdfstring{\raisebox{0pt}[\height][0pt]{Commodity}}{Commodity} Automotive Radars}   %

\author{Tingyu Shui\textsuperscript{1}, Yubin Choi\textsuperscript{2}, Bo Wu\textsuperscript{2}, Hang Qiu\textsuperscript{2}, and Walid Saad\textsuperscript{1}}
\affiliation{%
  \institution{
  \textsuperscript{1}Virginia Tech,
  \textsuperscript{2}University of California, Riverside  
  }
  \country{}
}
\renewcommand{\shortauthors}{Shui et al.}

\email{tygrady@vt.edu, ychoi149@ucr.edu, bwu109@ucr.edu, hangq@ucr.edu, walids@vt.edu}   %

\begin{abstract}

Millimeter wave radars are being widely deployed on vehicles and road-side units, making them natural platforms for vehicular \ac{ISAC}. However, existing radar-based \ac{ISAC} designs are limited to low data rates and compromised sensing accuracy. To this end, this paper presents \sysname, a framework that turns commercial off-the-shelf automotive radars into fast \ac{ISAC} links without hardware modifications. Unlike prior designs restricted to frequency modulation, \sysname unlocks joint phase shift keying and frequency shift keying modulation per frequency-modulated continuous-wave chirp via a nanosecond-level two-phase synchronization. Specifically, the \ac{RX} radar uses unmodulated pilots from \ac{TX} radar as references to align chirps across independent clocks, while a hierarchical frame structure and multi-stage demodulator ensure reliable symbol recovery. To preserve sensing, symbols are embedded as per-chirp phase and frequency offsets and removed during demodulation without distorting range or velocity. In over-the-air tests on two TI AWR2243 radars, \sysname is shown to synchronize within $5.1$\,s, keep chirp offset within $20$\,ns, and achieve an end-to-end rate of $123$\,kb/s (a $22$ times gain over SoTA design). For sensing target-detection reliability, it lowers detection F1 by only $5.4$ percentage points ($95.9\%$ to $90.5\%$), keeps range estimation error within $1.0$\,cm, and leaves angle and velocity estimation unaffected.

\end{abstract}

\maketitle
\acresetall
\section{Introduction}
\label{sec:intro}

Sensing and communication are two essential capabilities that support safe and efficient \ac{ITS} operations~\cite{10440160,11219062,s23083880}. Specifically, sensing enables vehicles and infrastructure to perceive surrounding traffic and detect hazards, whereas communication allows them to exchange perception outcomes and coordinate navigation in real time~\cite{11144483, 9732063,10208208}. For instance, \acp{RSU} equipped with sensing modalities and connected through \ac{C-V2X} are increasingly deployed along roadways~\cite{10375912}. These \acp{RSU} can perceive the surrounding environment via on-board sensors and transmit the sensing results to vehicles within its coverage to extend their sensing range \cite{10.1007/978-3-031-19842-7_7,mukhopadhyaycoopertrim}. \mbox{However}, deploying separate sensing and communication platforms incurs extra hardware and spectrum overhead. In this context, the concept of \ac{ISAC} is a promising solution for enhancing \ac{ITS} by delivering both functionalities simultaneously on a single hardware platform~\cite{10944644}. Fig.~\ref{fig:1.1} illustrates three vehicular \ac{ISAC} use cases. An \ac{ISAC}-equipped \ac{RSU} can broadcast occluded objects to nearby vehicles~(Fig.~\ref{fig:1.1.1}), offload congested \ac{C-V2X} traffic~(Fig.~\ref{fig:1.1.2}), and localize vehicles in \ac{GNSS}-denied tunnels~(Fig.~\ref{fig:1.1.3}). These functions extend perception beyond vehicles' onboard sensors while sustaining connectivity and positioning, which enhances road safety and efficiency of \ac{ITS}.
\usetikzlibrary{arrows.meta,decorations.pathmorphing,decorations.pathreplacing,patterns,positioning,fit,backgrounds,calc}
\definecolor{ckblue}{HTML}{1F5AA6}
\definecolor{ckred}{HTML}{D62728}
\definecolor{ckgreen}{HTML}{2CA02C}
\definecolor{ckorange}{HTML}{E08000}
\definecolor{ckgray}{HTML}{8C8C8C}
\definecolor{cklight}{HTML}{E8EEF7}
\tikzset{
  ck/box/.style={draw, rounded corners=1.5pt, align=center, font=\scriptsize, inner sep=2pt, minimum height=0.5cm},
  ck/arrow/.style={-{Stealth[length=1.6mm]}, thick},
  ck/link/.style={-{Stealth[length=1.6mm]}, thick, ckblue, decorate,
                  decoration={snake, amplitude=0.55mm, segment length=1.6mm, post length=1.8mm}},
  ck/sense/.style={fill=ckorange, fill opacity=0.18, draw=ckorange, draw opacity=0.7},
  ck/lbl/.style={font=\scriptsize, align=center, inner sep=1pt},
  ck/road/.style={fill=black!9},
  ck/lane/.style={white, line width=0.6pt, dash pattern=on 3pt off 3pt},
  ck/info/.style={ck/lbl, text=ckblue},      %
  ck/warn/.style={ck/lbl, text=ckred},       %
  ck/note/.style={ck/lbl, text=black!85},    %
  ck/hide/.style={pattern=north east lines, pattern color=black!55},
}
\providecommand{\ckcar}[3]{%
  \begin{scope}[shift={(#1)}, scale=#3]
    \fill[#2] (-0.5,0.09) rectangle (0.5,0.30);
    \fill[#2] (-0.30,0.30) -- (-0.18,0.48) -- (0.16,0.48) -- (0.30,0.30) -- cycle;
    \fill[white] (-0.15,0.33) -- (-0.08,0.44) -- (0.00,0.44) -- (0.00,0.33) -- cycle;
    \fill[white] (0.04,0.33) -- (0.04,0.44) -- (0.13,0.44) -- (0.22,0.33) -- cycle;
    \fill[black] (-0.30,0.09) circle (0.085); \fill[black] (0.30,0.09) circle (0.085);
  \end{scope}}
\providecommand{\cktruck}[3]{%
  \begin{scope}[shift={(#1)}, scale=#3]
    \fill[#2] (-0.75,0.10) rectangle (0.35,0.80); \fill[white, opacity=0.35] (-0.75,0.10) rectangle (0.35,0.80);
    \fill[#2] (0.38,0.10) rectangle (0.72,0.55);
    \fill[white] (0.48,0.36) rectangle (0.68,0.50);
    \fill[black] (-0.55,0.09) circle (0.09); \fill[black] (-0.30,0.09) circle (0.09); \fill[black] (0.55,0.09) circle (0.09);
  \end{scope}}
\providecommand{\ckradar}[2]{%
  \begin{scope}[shift={(#1)}, rotate=#2]
    \fill[ckred] (-0.06,-0.08) rectangle (0.06,0.08);
    \draw[ckred, line width=0.5pt] (0.10,0) ++(-30:0.08) arc (-30:30:0.08);
    \draw[ckred, line width=0.5pt] (0.10,0) ++(-30:0.15) arc (-30:30:0.15);
  \end{scope}}
\providecommand{\ckped}[1]{%
  \begin{scope}[shift={(#1)}]
    \fill[black] (0,0.62) circle (0.07);
    \draw[line width=1.1pt, line cap=round] (0,0.53) -- (0,0.28) (0,0.28) -- (-0.08,0.05) (0,0.28) -- (0.08,0.05) (-0.09,0.40) -- (0.09,0.46);
  \end{scope}}
\providecommand{\ckroad}[2]{%
  \fill[black!8] (#1,-0.06) rectangle (#2,0.0);
  \draw[black!45, line width=0.4pt] (#1,0) -- (#2,0);}
\providecommand{\ckcartop}[3]{%
  \begin{scope}[shift={(#1)}, rotate=#2]
    \fill[#3, rounded corners=0.8pt] (-0.22,-0.10) rectangle (0.22,0.10);
    \fill[white, opacity=0.75] (0.05,-0.075) rectangle (0.11,0.075);
    \fill[white, opacity=0.45] (-0.17,-0.07) rectangle (-0.13,0.07);
  \end{scope}}
\providecommand{\cktrucktop}[3]{%
  \begin{scope}[shift={(#1)}, rotate=#2]
    \fill[#3] (-0.40,-0.12) rectangle (0.24,0.12); \fill[white, opacity=0.35] (-0.40,-0.12) rectangle (0.24,0.12);
    \fill[#3, rounded corners=0.6pt] (0.26,-0.11) rectangle (0.40,0.11);
  \end{scope}}
\providecommand{\ckfov}[4]{%
  \fill[ckorange, opacity=0.16] (#1) -- ++(#2-#3:#4) arc[start angle=#2-#3, end angle=#2+#3, radius=#4] -- cycle;}
\providecommand{\ckdot}[1]{\fill[ckred] ($(#1)+(-0.045,-0.045)$) rectangle ($(#1)+(0.045,0.045)$);}
\providecommand{\ckicon}[4][]{\node[inner sep=0pt, #1] at (#2) {\includegraphics[height=#3cm]{fig/icons/#4}};}
\providecommand{\ckveh}[4]{\node[inner sep=0pt, rotate=#2-90] at (#1) {\includegraphics[height=#3cm]{fig/icons/#4}};}
\providecommand{\ckrsu}[2]{%
  \node[inner sep=0pt, anchor=south] at (#1) {\includegraphics[height=#2cm]{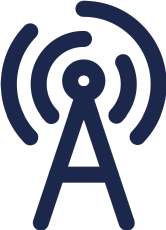}};
  \coordinate (rsu-radar) at ($(#1)+(0,0.52*#2)$);
  \fill[ckred, draw=white, line width=0.3pt] ($(rsu-radar)+(-0.08,-0.065)$) rectangle ($(rsu-radar)+(0.08,0.065)$);}
\tikzset{ck/beam/.style={fill=ckblue, fill opacity=0.16, draw=ckblue, draw opacity=0.9, line width=0.5pt}}
\providecommand{\ckbeam}[3][0.15]{%
  \coordinate (ckbA) at (#2); \coordinate (ckbB) at (#3);
  \path let \p1 = ($(ckbB)-(ckbA)$) in
    \pgfextra{\pgfmathsetmacro{\ckbAng}{atan2(\y1,\x1)}\pgfmathsetmacro{\ckbLen}{0.5*veclen(\x1,\y1)}%
              \xdef\ckbAngG{\ckbAng}\xdef\ckbLenG{\ckbLen}};
  \begin{scope}[shift={($(ckbA)!0.5!(ckbB)$)}, rotate=\ckbAngG]
    \path[ck/beam] (0,0) ellipse [x radius=\ckbLenG pt, y radius=#1 cm];
  \end{scope}}
\providecommand{\ckradarmod}[3]{%
  \begin{scope}[shift={(#1)}, xscale=#3*#2, yscale=#2]
    \fill[ckred!88!black, rounded corners=1.2pt] (-0.5,-0.28) rectangle (0.5,0.28);
    \fill[black!80, rounded corners=0.6pt] (-0.40,-0.15) rectangle (-0.12,0.13);
    \foreach \k in {0,...,3} {\draw[white, line width=0.35pt] (-0.40+0.07+0.07*\k,0.13) -- ++(0,0.05)
                                                               (-0.40+0.07+0.07*\k,-0.15) -- ++(0,-0.05);}
    \draw[white!80!ckred, line width=0.35pt] (-0.12,0.06) -- (0.02,0.13) (-0.12,-0.08) -- (0.02,-0.13);
    \foreach \k in {0,1,2} \fill[white] (0.04+0.14*\k,0.09) rectangle ++(0.08,0.08);
    \foreach \k in {0,...,3} \fill[white!75!ckorange] (0.04+0.105*\k,-0.17) rectangle ++(0.065,0.08);
    \draw[ckred, line width=0.7pt] (0.55,0) ++(-35:0.07) arc (-35:35:0.07);
    \draw[ckred, line width=0.7pt] (0.55,0) ++(-35:0.15) arc (-35:35:0.15);
  \end{scope}}

\begin{figure*}[t]
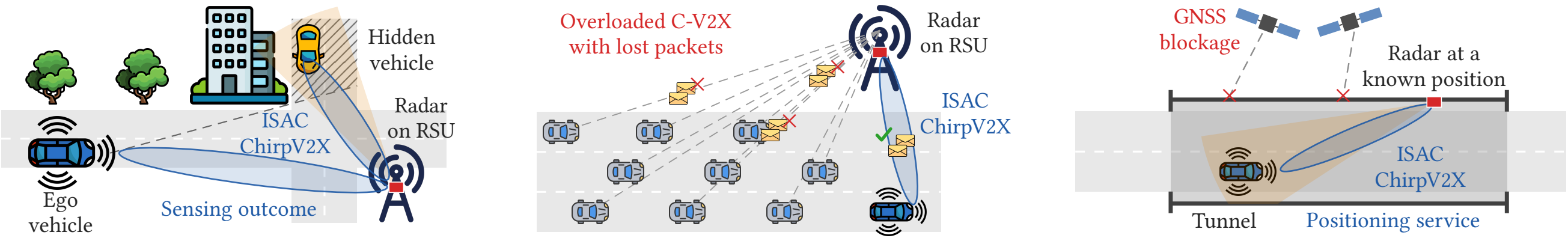

    \centering
    \subcaptionbox{Cooperative perception\label{fig:1.1.1}}[0.32\textwidth]{%
        \input{fig_latex/tikz/fig1a_coop}%
    }\hfill
    \subcaptionbox{Complementary link to enhance V2X\label{fig:1.1.2}}[0.32\textwidth]{%
        \input{fig_latex/tikz/fig1b_cv2x}%
    }\hfill
    \subcaptionbox{\ac{GNSS}-denied positioning\label{fig:1.1.3}}[0.32\textwidth]{%
        \input{fig_latex/tikz/fig1c_pnt}%
    }
    \vspace{-4mm}
    \caption{Illustrative \ac{ISAC}-assisted \ac{ITS} use cases via \sysname.}
    \label{fig:1.1}
    \vspace{-3mm}
\end{figure*}%

Despite this promise, realizing \ac{ISAC} in current vehicular networks remains challenging. Specifically, to achieve an acceptable sensing resolution for \ac{ITS}, \ac{ISAC} must operate in high-frequency bands such as \ac{mmWave}, whereas existing vehicular communication technologies such as \ac{DSRC} and \ac{C-V2X} operate at much lower frequencies~\cite{7786130}. Meanwhile, while 5G and 6G are moving toward higher frequencies, adding dedicated \ac{mmWave} radios to vehicles and roadways remains costly and slow to deploy. Fortunately, vehicular networks already encompass automotive radars that can be viewed as complete mmWave transceivers. With RF front-ends already onboard, \ac{mmWave} radars are natural candidates for enabling low-cost vehicular \ac{ISAC}. However, these radars are inherently designed for sensing rather than communication, lacking built-in capabilities for data modulation.

To address this challenge, two categories of \ac{ISAC} solutions have emerged \cite{10742122,10233570,11192540,10345495, 10289278,11125281,10149620,temiz2026fmcwbasedintegratedsensingcommunication,8628364,wei2026radarcom}: communication-centric approaches that add sensing capabilities to communication devices, and radar-centric approaches that embed communication into existing radars. The first category typically implements joint waveforms such as \ac{OFDM} on wideband \acp{SDR}~\cite{10742122,10233570,11192540,10345495}. However, such communication-centric approaches are challenging to implement for vehicular networks due to the high cost of deploying new high-frequency communication hardware across vehicles and infrastructure. Moreover, it is challenging to integrate such \ac{SDR}-based prototype on vehicle with high-mobility. The second category directly reuses the automotive radars that are already deployed at scale~\cite{10289278,11125281,10149620,temiz2026fmcwbasedintegratedsensingcommunication,8628364,wei2026radarcom}. Despite this \mbox{practical} advantage, existing radar-centric works still face \mbox{several} \mbox{limitations}. Specifically, they either 1) remain limited to proof-of-concept setups rather than true \ac{OTA} systems~\cite{8628364,temiz2026fmcwbasedintegratedsensingcommunication}, or 2) rely on a wired synchronization link between the TX and RX~\cite{10149620}, which is infeasible in deployment, or 3) achieve only low communication throughput at the cost of significantly degraded sensing accuracy~\cite{10289278,11125281,wei2026radarcom}. 

\looseness=-1
The main contribution of this paper is to develop a new system that turns \ac{COTS} automotive \ac{mmWave} radars into \ac{ISAC} links by 1) eliminating the wired connection between the TX and RX, 2) incorporating the phase domain of the chirps in addition to the frequency domain to improve the communication rate, and 3) preserving the sensing fidelity of \ac{mmWave} radar. To this end, we propose \sysname, a vehicular \ac{ISAC} system that encodes joint \ac{PSK} and \ac{FSK} symbols on every \ac{FMCW} chirp. \sysname synchronizes the two radars \ac{OTA} without any wired connection and achieves an end-to-end rate of $123$\,kb/s without sacrificing sensing fidelity. By building \sysname, we address three fundamental challenges: 

\parae{$\bullet$ \Ac{OTA} Synchronization.} De-chirping modulated \ac{FMCW} signals requires TX and RX ramps to align within nanoseconds so the mixed \ac{IF} signal stays within the receiver passband. However, \ac{COTS} radars lack built-in synchronization interfaces, limiting prior designs to coarse timing alignment and leaving phase modulation unexploited. To achieve fine-grained synchronization without wired connection, \sysname passively uses incoming TX chirps as \ac{OTA} timing references and dynamically tunes the RX chirp parameters to lock onto the TX.

\parae{$\bullet$ Inter-Radar Frequency Offset.} Independent \ac{LO} clocks on \ac{COTS} radars exhibit \ac{ppm}-level offsets that translate into hundreds of \si{\kilo\hertz} of carrier drift at \ac{mmWave} frequencies. This drift rapidly rotates the \ac{IF} phase across chirps and gradually shifts chirp timing, corrupting \ac{PSK} constellations and misaligning \ac{FSK} tones. To address this drift, \sysname uses a hierarchical frame structure with sparse unmodulated pilots to track local frequency and phase variations, enabling coherent demodulation and sustained timing lock.

\parae{$\bullet$ Joint \ac{PSK}-\ac{FSK} Demodulation.} Under joint modulation, \ac{FSK} frequency shifts couple with synthesizer phase continuity and frequency-dependent hardware offsets, introducing cumulative phase shifts onto subsequent \ac{PSK} symbols. Consequently, frequency and phase symbols cannot be demodulated independently. To decouple both domains, \sysname uses a multi-stage demodulator that first resolves \ac{FSK} tones and then cancels their induced phase offsets and static hardware errors to recover \ac{PSK} symbols.

\paraspace\noindent
Our key contributions are summarized as follows:
\begin{itemize}[leftmargin=*,itemsep=6pt]   %
\item We design \sysname, a novel framework that turns \ac{COTS} automotive \ac{mmWave} radars into fast \ac{ISAC} links by modulating joint \ac{PSK} and \ac{FSK} symbols onto every \ac{FMCW} chirp without wired synchronization. 
\item We propose a two-phase synchronization algorithm that passively listens to incoming TX chirps and tunes the RX chirp profile to lock onto the TX within $5.1$\,s, holding the timing offset within $20$\,ns to enable chirp demodulation.
\item We introduce a hierarchical frame structure with a preamble and paired pilot chirps bracketing each subframe. With these references, the RX tracks local per-chirp clock drift, unwraps phase across data chirps, and maintains continuous TX--RX alignment at low pilot overhead.
\item We develop a multi-stage demodulator that sequentially resolves the drifting beat frequency, clock-induced drift, cross-domain phase coupling, and static hardware errors. Under joint 8-\ac{PSK}/64-\ac{FSK} modulation, it achieves a \ac{PSK} phase error of $8.1^\circ$ and an \ac{FSK} \ac{SER} below $0.01$\,\%.
\item We implement \sysname on two \ac{COTS} TI AWR2243 radars, achieving a \ac{OTA} communication rate of $123$\,kb/s (a $22$ times communication rate gain over SoTA design~\cite{wei2026radarcom}). Meanwhile, \sysname achieves a detection F1 score of $90.5$\,\%, maintaining reliable target detection (only $5.4$\,\% below unmodulated \ac{FMCW} frames). 
\end{itemize}

\vspace{-3mm}   %
\section{Background and Motivation}
\label{sec:background}
\begin{figure}[t]
    \tikzset{plab/.style={fill=white, fill opacity=0.85, text opacity=1, inner sep=1pt, rounded corners=1pt,
        font=\fontsize{6}{6.5}\selectfont\bfseries, align=center}, parr/.style={-stealth, line width=0.7pt, black, shorten <=0.5pt}, rbox/.style={draw=#1, line width=0.9pt}, rlab/.style={plab, text=#1}}
    \centering
    \subcaptionbox{\label{fig:2.2_device.1} Test environment}{%
        \begin{tikzpicture}   %
            \node[anchor=south west, inner sep=0] (im) at (0,0) {\includegraphics[width=0.494\columnwidth]{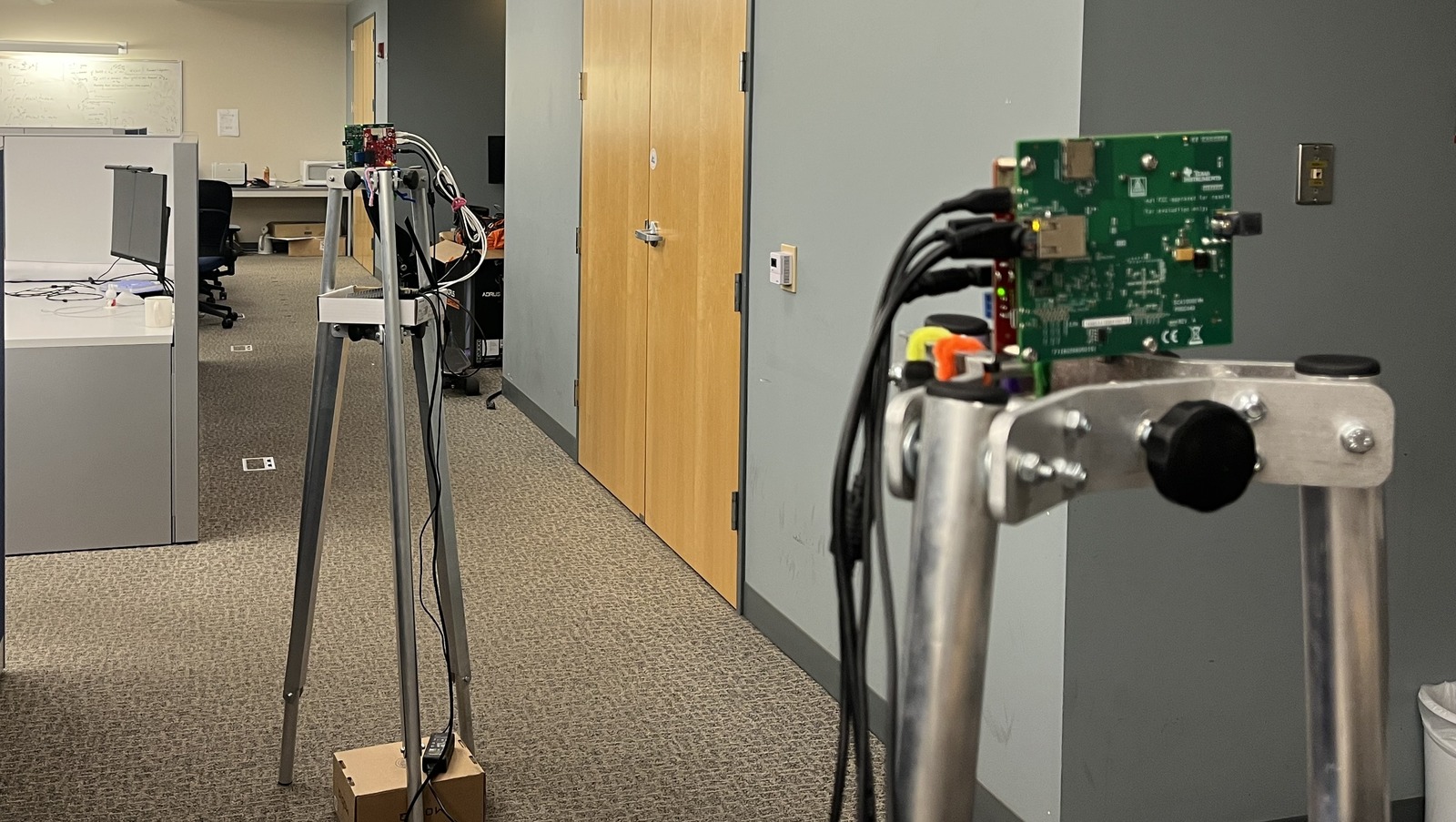}};
            \useasboundingbox (im.south west) rectangle (im.north east);
            \begin{scope}[x={(im.south east)}, y={(im.north west)}]
                \draw[rbox=ckred] (0.672,0.540) rectangle (0.858,0.852); \node[rlab=ckred] at (0.765,0.925) {TX radar};
                \draw[rbox=ckblue] (0.228,0.782) rectangle (0.280,0.862); \node[rlab=ckblue] at (0.254,0.935) {RX radar};
            \end{scope}
        \end{tikzpicture}%
    }\hfill
    \subcaptionbox{\label{fig:2.2_device.2} \ac{GNSS} synchronization}{%
        \begin{tikzpicture}
            \node[anchor=south west, inner sep=0] (im) at (0,0) {\includegraphics[width=0.476\columnwidth]{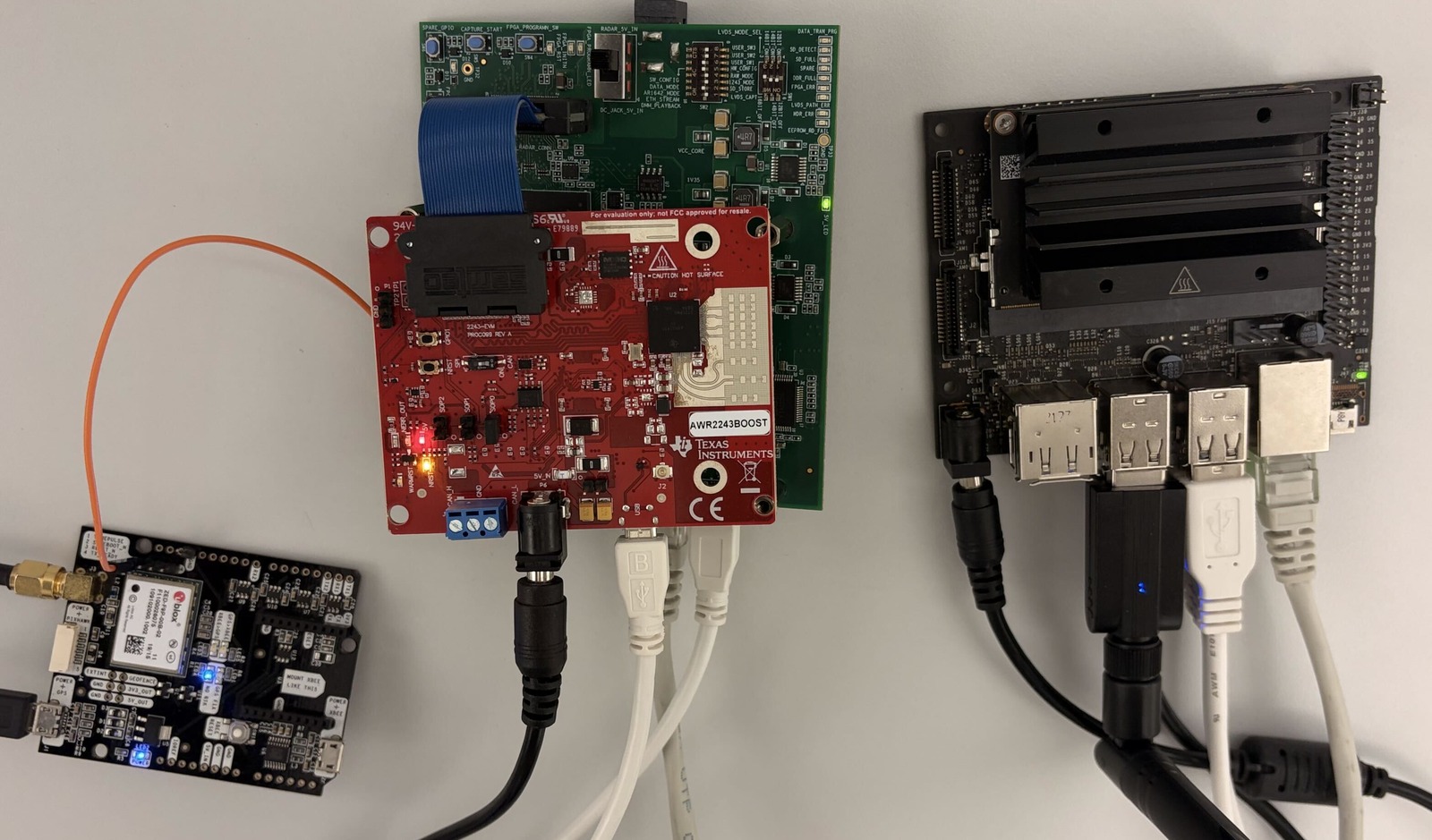}};
            \useasboundingbox (im.south west) rectangle (im.north east);   %
            \begin{scope}[x={(im.south east)}, y={(im.north west)}]
                \node[plab] (n) at (0.185,0.93) {DCA1000EVM}; \draw[parr] (n) -- (0.45,0.86);
                \node[plab] (n) at (0.12,0.68) {mmWave\\radar}; \draw[parr] (n) -- (0.32,0.60);
                \node[plab] (n) at (0.12,0.46) {GNSS\\receiver}; \draw[parr] (n) -- (0.12,0.31);
                \node[plab] (n) at (0.61,0.95) {Jetson}; \draw[parr] (n) -- (0.70,0.83);
            \end{scope}
        \end{tikzpicture}%
    }
    \vspace{-4mm}
    \caption{Setup of the empirical study}
    \label{fig:2.2_device}
    \vspace{-3mm}
\end{figure}
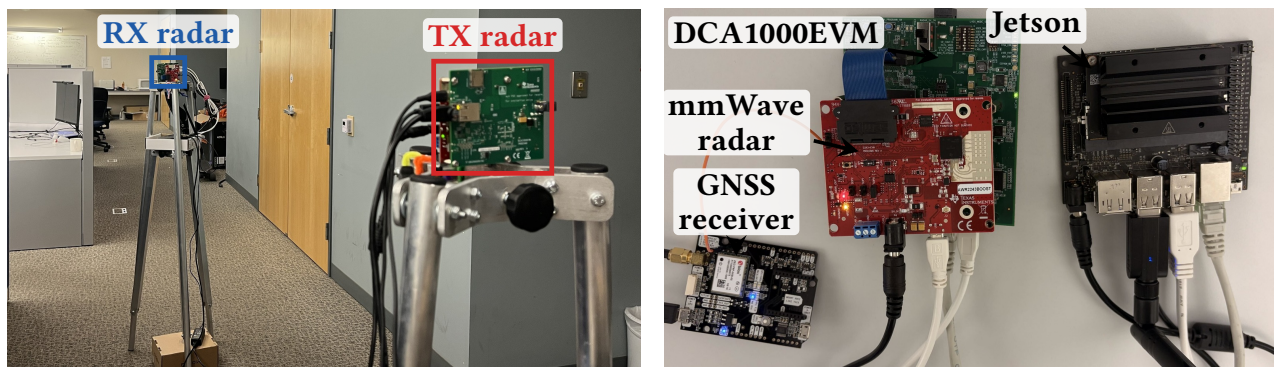%

\parab{\Ac{FMCW} Radar Primer.}
\Ac{FMCW} is the most common waveform used in commercial \ac{mmWave} radar, where periodic chirps are transmitted and the echoes reflected by targets are used for environment perception. For a frame of $L$ sequential chirps, the transmitted \ac{FMCW} signal of chirp $l \in \left\{0, \ldots, L-1\right\}$ can be given by
\begin{equation}
    \label{eq:st}
    s_{\mathrm{t}}(l, t) = A_t \exp \left\{ j (2\pi f_{\mathrm{c}} t + \pi K t^2 ) \right\}, \quad t \in [0, T),
\end{equation}
where $A_t$ is the transmitting signal amplitude, $f_c$ is the carrier frequency, and $K \triangleq B/T$ is the chirp slope with sweep bandwidth $B$ and chirp duration $T$. After reaching a target at distance $d$, $s_{\mathrm{t}}(l, t)$ is reflected with a propagation delay $\tau$. Then, the echo is mixed with $s_{\mathrm{t}}(l, t)$ and down-converted, resulting in the \ac{IF} signal
\begin{equation}
\label{eq:sIF_1D}
\begin{aligned}
    s_{\mathrm{IF}}(l, t) 
    &  \approx A_{\mathrm{IF}} \exp \left\{ j ( 2\pi K \tau t + 2\pi f_c \tau) \right\},
\end{aligned}
\end{equation}
where $A_{\mathrm{IF}}$ represents the \ac{IF} signal amplitude. In \eqref{eq:sIF_1D}, the quadratic term $\pi K \tau^2$ in the phase term is ignored since $\pi K \tau^2 \ll 2\pi f_c \tau$ in typical \ac{FMCW} radar use cases \cite{10.1145/3680207.3723479,10.1145/3711875.3729155}. Finally, 1D-\ac{FFT} across fast-time $t$ is applied to \eqref{eq:sIF_1D} for range estimation, where the \ac{IF} frequency $f_{\mathrm{IF}} \triangleq K \tau$ can be extracted from the peak bin index to derive $d = \tau c / 2 = c f_{\mathrm{IF}} / (2K) $, where $c$ is the speed of light.

Velocity estimation follows a similar principle over multiple consecutive chirps. 
When the target is moving with a radial velocity $v$, the propagation delay varies across chirps as $\tau_l = 2(d + v l T)/c$. By substituting $\tau_l$ into \eqref{eq:sIF_1D}, we have
\begin{equation}
\label{eq:sIF_2D}
\begin{aligned}
    s_{\mathrm{IF}}(l, t) 
    & \approx A_{\mathrm{IF}} \exp \left\{ j 2 \pi \left( K \tau t + f_c \tau + 2vlT f_c / c \right) \right\},
\end{aligned}
\end{equation}
where $ 2KtvlT / c \ll K \tau t$ is ignored \cite{10.1145/3680207.3723479,10.1145/3711875.3729155}. 
Across all $L$ chirps, the complex-value 1D-\ac{FFT} samples at the target range bin can be extracted, which forms a sinusoidal tone sequence with frequency $f_{\mathrm{v}} \triangleq 2v f_c / c$ in slow-time $l$. Accordingly, applying a 2D-\ac{FFT} across $l$ yields a spectral peak at $f_{\mathrm{v}}$ and we can derive the radial velocity of the target as $v = c f_{\mathrm{v}} / (2 f_{\mathrm{c}})$.

\parab{System Design Motivation.}
We start by considering a basic \ac{ISAC} setup in which a TX radar transmits data to an RX radar while simultaneously sensing the environment, as illustrated in Fig.~\ref{fig:2.2_device.1}. To isolate waveform behavior from timing offsets, we first synchronize both radars via a u-blox F9P \ac{GNSS} receiver (Fig.~\ref{fig:2.2_device.2}), which sends a \SI{2}{\micro\second} pulse every \SI{5}{\milli\second} to each radar's \texttt{SYNC\_IN} pin to start frames simultaneously. We will later replace this \ac{GNSS} trigger with our \ac{OTA} synchronization in Sec.~\ref{sec:design:sync}. Both radars are configured in the hardware-trigger mode and thus start each frame at a pulse. Note that the pulses only align the frame starts, while each radar still derives its chirps from its own independent reference clock. A naive implementation of \ac{ISAC}, based on \ac{FMCW} radars, is to modulate data into the TX radar's transmitted \ac{FMCW} signal such that the RX radar can demodulate based on its received signal. Specifically, adopting joint \ac{FSK}-\ac{PSK} modulation, the \ac{ISAC} \ac{FMCW} signal can be given by
\begin{equation}
    \label{eq:stx}
    s_{\mathrm{tx}}(l, t) =  A_t \exp \left\{ j (2\pi \left(f_{\mathrm{c}} + \Delta f_l \right) t + \pi K t^2 + \theta_l ) \right\},
\end{equation}
where $\Delta f_l$ and $\theta_l$, detailed in \S\ref{sec:bg:model}, represent the per-chirp modulated \ac{FSK} and \ac{PSK} symbols, respectively. 

\begin{figure}[t]
    \centering
    \subcaptionbox{\label{fig:2.2.2} Constellation of 4-\ac{PSK}}{%
        \includegraphics[width=0.49\columnwidth]{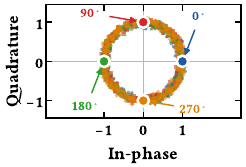}%
    }\hfill
    \subcaptionbox{\label{fig:2.2.3} Peak offset of 4-\ac{FSK}}{%
        \includegraphics[width=0.49\columnwidth]{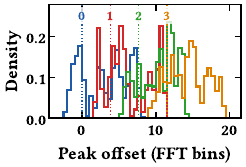}%
    }
    \vspace{-4mm}
    \caption{Performance of a vanilla demodulator.}
    \label{fig:2.2}
    \vspace{-3mm}
\end{figure}%

\begin{figure*}[t]
    \centering
    \begin{minipage}[b]{0.485\textwidth}
        \centering
        \subcaptionbox{Debt vs \ac{FSK} symbol\label{fig:3.2.1}}{%
            \includegraphics[width=0.49\linewidth]{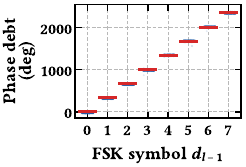}%
        }\hfill
        \subcaptionbox{\ac{IF} phase of $d_l=0$\label{fig:3.2.2}}{%
            \includegraphics[width=0.49\linewidth]{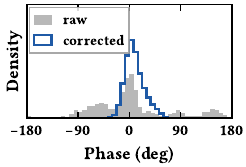}%
        }
        \vspace{-4mm}
        \caption{Phase debt on the \ac{GNSS}-synchronized link.}
        \label{fig:3.2}
    \end{minipage}\hfill
    \begin{minipage}[b]{0.485\textwidth}
        \centering
        \subcaptionbox{Clock offset\label{fig:3.3.1}}{%
            \includegraphics[width=0.49\linewidth]{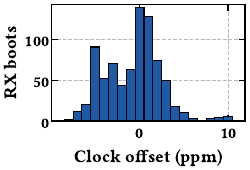}%
        }\hfill
        \subcaptionbox{\ac{IF} phase and frequency \label{fig:3.3.2}}{%
            \includegraphics[width=0.49\linewidth]{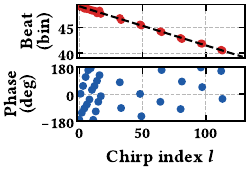}%
        }
        \vspace{-3mm}
        \caption{Impact of the independent clocks.}
        \label{fig:3.3}
    \end{minipage}
    \vspace{-3mm}
\end{figure*}%

Using the received signal at the RX, we evaluate a vanilla demodulator under pure \ac{PSK} modulation (Fig.~\ref{fig:2.2.2}) and joint \ac{PSK}-\ac{FSK} modulation (Fig.~\ref{fig:2.2.3}). Specifically, the RX generates a reference \ac{FMCW} signal and mixes it with the received signal to obtain the \ac{IF} signal, from which it extracts the peak frequency and initial phase to estimate $\Delta f_l$ and $\theta_l$, respectively. However, as shown in Fig.~\ref{fig:2.2}, the vanilla demodulator fails to distinguish the modulated symbols for both \ac{PSK} and \ac{FSK}, even at low modulation orders. In Fig.~\ref{fig:2.2.2}, the 4-\ac{PSK} constellation disperses into a continuous ring. In Fig.~\ref{fig:2.2.3}, we measure \ac{IF} frequency in \ac{FFT} bins, where each bin equals the 1D-\ac{FFT} frequency resolution of a single chirp. As shown in Fig.~\ref{fig:2.2.3}, the peak frequency offset distributions heavily overlap under joint 4-\ac{PSK} and 4-\ac{FSK} modulation.
This failure occurs because the ideal signal model \eqref{eq:stx} omits hardware-induced phase and frequency distortions, which motivates a refined \ac{ISAC} signal model for the whole \sysname design.

\vspace{-2mm}
\section{Refined \ac{ISAC} Signal Model}
\label{sec:bg:model}
The failed demodulation in Fig.~\ref{fig:2.2} stems from two signal impairments on \ac{COTS} radars. First, a \ac{ppm}-level offset between the two radars' independent \SI{40}{\mega\hertz} clocks becomes hundreds of \si{\kilo\hertz} of carrier frequency offset at \SI{77}{\giga\hertz}, which rotates the \ac{IF} phase rapidly from chirp to chirp. The same offset also causes chirp timing drift between the radars, sliding the beat frequency and shifting \ac{FSK} tones into adjacent symbol bins. Second, joint \ac{PSK}-\ac{FSK} modulation couples these clock drifts with frequency-dependent static transceiver offsets, so each \ac{FSK} tone carries its own phase reference. Moreover, because the \ac{LO} synthesizer is phase-continuous, each frequency-shifted chirp adds extra carrier phase to all subsequent \ac{PSK} symbols. Thus, we refine the ideal \ac{ISAC} \ac{FMCW} signal model in \eqref{eq:stx} to incorporate these impairments.

\parab{Joint modulation.} As discussed earlier, to fully leverage \ac{FMCW} radar signal, we adopt a per-chirp joint \ac{PSK}-\ac{FSK} modulation. For the $l$-th chirp of a frame, the \ac{PSK} component modulates the initial phase as $\theta_l = c_l \Delta\theta$, where $c_l \in \{0, \dots, 2^{N}-1\}$ is the phase symbol, $N$ is the number of \ac{PSK} bits per chirp and $\Delta\theta = 2\pi / 2^N$ is the constellation step. At the same time, the \ac{FSK} component modulates the start frequency of the chirp as $\Delta f_l = F[d_l]$, where $d_l \in \{0, \dots, 2^{M}-1\}$ is the frequency symbol, $M$ is the number of \ac{FSK} bits per chirp and $F[\cdot]$ is a table of $2^{M}$ frequency offsets with $F[0] = 0$. 

\parab{The \ac{ISAC} chirp at the TX.} Due to the signal impairments shown in \S\ref{sec:background}, we refine the nominal modulated \ac{FMCW} signal given in \eqref{eq:stx} as follows
\begin{equation}
    \label{eq:stx_true}
    s_{\mathrm{tx}}(l, t) = \exp \left\{ j \left(2\pi (f_c + \Delta f_l) t + \pi K t^2 + \theta_l + \psi_l \right) \right\},
\end{equation}
where $\psi_l$ is an extra phase term stemming from the \ac{FSK} modulation. Specifically, when the \ac{FSK} symbol of chirp $m$ shifts the synthesizer by $\Delta f_m$, the phase-continuous synthesizer accumulates an extra carrier phase of $\Delta \psi_m = 2\pi\Delta f_m T$ while it holds the offset, which we call \emph{per-chirp phase debt}. This happens because the synthesizer's carrier phase is the running integral of frequency, which will not be reset between chirps. Over the chirp duration $T$, the frequency offset $\Delta f_m$ advances the phase by $2\pi\Delta f_m T$ beyond an unmodulated chirp. This extra phase is carried into all later chirps of the frame, which yields the \emph{accumulated phase debt}
\begin{equation}
    \label{eq:debt}
    \psi_l = \left(\sum_{m<l}\Delta\psi_m\right) \bmod 2\pi = \left(2\pi T \sum_{m < l} \Delta f_m \right) \bmod{2\pi}.
\end{equation}
We validate \eqref{eq:debt} on the \ac{GNSS}-synchronized link (\S\ref{sec:background}) using a joint 8-\ac{PSK} 8-\ac{FSK} frame. Specifically, we remove the known \ac{PSK} symbols from the phase differences $\phi_{l+1} - \phi_l$ and group them by the \ac{FSK} symbol $d_l$. As shown in Fig.~\ref{fig:3.2.1}, we can obtain clusters whose centers scale linearly with $d_l$. Furthermore, removing $\psi_l$ from the \ac{IF} phase of chirps with $d_l = 0$ collapses their phase spread from $66.8^\circ$ into a sharp peak of $17.7^\circ$ (Fig.~\ref{fig:3.2.2}), confirming 
efficacy of 
\eqref{eq:debt}.

\parab{The \ac{IF} signal at the TX.} To sense a target of echoing delay $\tau_{\mathrm{sen}}$, the TX de-chirps the echo $s_{\mathrm{tx}}(l, t - \tau_{\mathrm{sen}})$ against its own \ac{LO} chirp. Since the \ac{LO} comes from the synthesizer before the phase shifter, it shares $\Delta f_l$ and $\psi_l$ with the transmitted chirp, but does not contain $\theta_l$. Thus, the \ac{IF} signal is given by
\begin{equation}
\label{eq:ssIF}
    s_{\mathrm{sen,IF}}(l, t) = A_{\mathrm{sen}} \exp \{ -j ( 2\pi (K t + f_c + \Delta f_l)\tau_{\mathrm{sen}} + \theta_l ) \},   %
\end{equation}
where $A_{\mathrm{sen}}$ is the TX's \ac{IF} amplitude. In \eqref{eq:ssIF}, the phase debt $\psi_l$ is canceled and the \ac{IF} frequency is unaffected by the data. Hence, the standard range estimation still holds. Only $\theta_l$ and a range-dependent \ac{FSK} phase $2 \pi \Delta f_l \tau_{\text{sen}}$ remain, which can be removed before velocity and angle estimation (\S\ref{sec:design:calib}).

\parab{The \ac{IF} signal at the RX.} The RX de-chirps its received signal against its own \ac{LO} chirp $s_{\mathrm{rx}} (l, t) = \exp \{ j (2\pi f_c^{'} t + \pi K t^2) \}$, where $f_{c}^{'}$ is the carrier frequency of the RX. Although both radars are set to the same carrier frequency, the independent reference clocks introduce a carrier frequency offset $\Delta f_c = f_c^{'} - f_c$. As shown in Fig.~\ref{fig:3.3.1}, where the RX measures this offset at every boot from the drift of the TX chirps during its coarse frame alignment (\S\ref{sec:design:sync}), this offset is at the \ac{ppm} level, ranging from $-8.9$ to $+11.0$\,\ac{ppm}. For instance, an offset of $4.6$\,\ac{ppm} becomes $\Delta f_c \approx \SI{354}{\kilo\hertz}$, \ie $8.9$ full turns of phase within a single \SI{25}{\micro\second} chirp, rendering demodulation by directly reading the absolute \ac{IF} phase infeasible.
Moreover, the clock offset introduces a clock skew $\eta = \Delta f_c / f_c$, which causes a cumulative timing drift $\eta l T$ for the $l$-th chirp of a frame. Specifically, since each radar times its chirps with its own clock, the RX measures the TX chirp period as $T(1+\eta)$ rather than $T$. Thus, even if chirp $0$ of the two radars starts at exactly the same time, chirp $l$ of the TX starts $\eta lT$ later than chirp $l$ of the RX.
Moreover, to align with the TX chirps, the RX needs to apply a per-frame trigger offset $\Delta\tau$, which stays constant within a frame and is updated between frames during synchronization (\S\ref{sec:design:sync}). Thus, the signal of chirp $l$ received by the RX will be $s_{\mathrm{tx}}(l, t - \tau_l)$ with $\tau_l \triangleq \tau_{\mathrm{comm}} + \Delta\tau + \eta lT$, where $\tau_{\mathrm{comm}}$ is the one-way travel time between TX and RX. The IF signal at the RX is then
\begin{equation}
\label{eq:comm_if}
\begin{split}
s_{\mathrm{comm,IF}}(l, t)
\approx & \ A_{\mathrm{comm}} \exp \left\{ -j 2 \pi \left( \Delta f_c + \Delta f_l - K \tau_l \right) t\right\} \\
& \ \times \exp \left\{ -j \left( \theta_l + \psi_l - 2\pi (f_c + \Delta f_l)\,\tau_l \right) \right\},
\end{split}
\end{equation}
where $A_{\mathrm{comm}}$ is the \ac{IF} amplitude at the RX, and the minor second-order and cross terms are dropped as in \eqref{eq:sIF_1D}. Accordingly, the \ac{IF} frequency of chirp $l$ can be given by
\begin{equation}
\label{eq:freqmodel}
    f_{\mathrm{comm,IF}}(l) \triangleq \nu + \Delta f_l - \underbrace{K \eta lT}_{\text{(a) frequency slide}} ,
\end{equation}
where $\nu \triangleq \Delta f_c - K \tau_{\mathrm{comm}} - K \Delta\tau$ is a per-frame constant. Term (a) indicates that, even when both radars stand still, the growing ramp misalignment $\eta lT$ shifts the \ac{IF} frequency of each chirp by $K\eta T$ relative to the previous one. For example, at a $7.9$\,\ac{ppm} clock offset, the \ac{IF} frequency of unmodulated pilots drifts across $9.8$ range bins over the $130$ chirps of the frame in Fig.~\ref{fig:3.3.2}. In the same figure, the \ac{IF} phase of these pilots spreads across the entire unit circle. To characterize this behavior, we next model the \ac{IF} phase as
\begin{equation}
\label{eq:phasemodel}
\begin{split}
& \Phi_{\mathrm{comm,IF}}(l) \triangleq
\theta_l \;-\; \underbrace{2\pi f_c(\tau_{\mathrm{comm}} + \Delta\tau)}_{\text{(b) frame constant}}
 \;-\; \underbrace{2\pi f_c\,\eta\,lT}_{\text{(c) clock drift}} \\
& \quad \;+\; \underbrace{\psi_l}_{\text{(d) phase debt}}  -\; \underbrace{2\pi \Delta f_l(\tau_{\mathrm{comm}} + \Delta\tau)}_{\text{(e) slot constant}}  \;-\; \underbrace{2\pi \Delta f_l\,\eta\,lT}_{\text{(f) slot drift}}.
\end{split}
\end{equation}
In \eqref{eq:phasemodel}, term (b) is an unknown per-frame constant, term (c) is a linear drift across chirps, term (d) is the accumulated phase debt, term (e) is an unknown per-chirp constant determined by the \ac{FSK} symbol, and term (f) is similar to (c), varying across chirps while also determined by the per-chirp \ac{FSK} symbol. Accordingly, both the \ac{IF} frequency and phase of a chirp are dominated by unknown and dynamic terms, which explains the failure of the vanilla demodulator (\S\ref{sec:background}). Recovering $\Delta f_l$ and $\theta_l$ from \eqref{eq:freqmodel} and \eqref{eq:phasemodel} therefore requires removing the impact of terms (a) through (f), which guides the design of \sysname in the next section.

\vspace{-3mm}   %
\section{\sysname Design}
\label{sec:design}
\parab{Overview.}
The proposed \sysname facilitates the \ac{ISAC} link between two \ac{COTS} automotive \ac{mmWave} radars without requiring a wired connection. In \sysname, two radars operate in half-duplex mode, i.e, each unit acts as either the TX or the RX. Specifically, the TX keeps transmitting modulated \ac{FMCW} frames, while capturing its echoes from the environment for monostatic radar sensing. The RX does not transmit. Instead, it first runs the synchronization module (\S\ref{sec:design:sync}) to find the TX and align its own frames and chirps to those of the TX. Afterwards, the RX de-chirps each received chirp against its local chirp ramp according to the TX's frame structure (\S\ref{sec:design:framestr}) and passes the \ac{IF} signal to the multi-stage demodulator, which consists of beat tracking module (\S\ref{sec:design:beat}), the phase recovery module (\S\ref{sec:design:phase}), and the calibration and refinement module (\S\ref{sec:design:calib}). The working flow of \sysname is shown in Fig.~\ref{fig:3.1.1}.%

\begin{figure}[t]
    \centering
    \input{fig_latex/tikz/fig4a_flow}
    \vspace{-4mm}
    \caption{Working flow of \sysname.}
    \label{fig:3.1.1}
    \vspace{-1mm}   %
\end{figure}%

\vspace{-3mm}   %

\subsection{Synchronization Module}
\label{sec:design:sync}
\begin{figure*}[t]
    \centering
    \begin{minipage}[b]{0.485\textwidth}
        \centering
        \subcaptionbox{Usable \ac{IF} band\label{fig:sync0.1}}{%
            \includegraphics[width=0.49\linewidth]{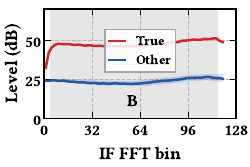}%
        }\hfill
        \subcaptionbox{A 64-\ac{FSK} ladder\label{fig:sync0.2}}{%
            \includegraphics[width=0.49\linewidth]{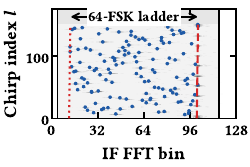}%
        }
        \vspace{-4mm}
        \caption{Requirement on the RX trigger offset.}
        \label{fig:sync0}
    \end{minipage}\hfill
    \begin{minipage}[b]{0.485\textwidth}
        \centering
        \subcaptionbox{Blips at the parked RX\label{fig:sync1.1}}{%
            \includegraphics[width=0.49\linewidth]{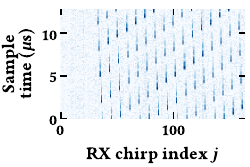}%
        }\hfill
        \subcaptionbox{Chirp offset over \SI{5}{\minute}\label{fig:sync1.2}}{%
            \includegraphics[width=0.49\linewidth]{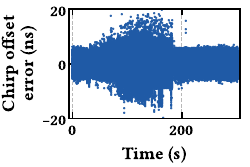}%
        }
        \vspace{-3mm}
        \caption{Two-phase synchronization.}
        \label{fig:sync1}
    \end{minipage}
    \vspace{-3mm}
\end{figure*}%

The goal of synchronization is to keep the \ac{IF} frequency of the received TX signal within the usable passband $\mathcal{B}$ of the RX \ac{IF} chain. With $N_s$ complex samples per chirp at rate $F_s$, each \ac{IF} bin spans $F_s/N_s$, and we define the clean bin range as $\mathcal{B} = [k_{\mathrm{lo}}, k_{\mathrm{hi}}]$. As shown in Fig.~\ref{fig:sync0.1}, under our setup of $N_s = 128$ and $F_s = \SI{10}{\mega\hertz}$, the true peak sits about \SI{20}{dB} above spurious peaks only within $\mathcal{B} = [4, 116]$, bounded below by the \ac{IF} high-pass filter and above by the \ac{IF} anti-aliasing filter. As a result, for successful dechirping, the RX must align its chirp start time with the TX to hold a proper ramp offset $\tau$. Since both radars share the ramp slope $K$, a ramp offset $\tau$ places an unmodulated pilot at bin $k_{\mathrm{p}} = N_s K \tau / F_s$, confining $\mathcal{B} = [k_{\mathrm{lo}}, k_{\mathrm{hi}}]$ to a ramp-offset span of $(k_{\mathrm{hi}} - k_{\mathrm{lo}})F_s/(N_s K)$. Meanwhile, each \ac{FSK} symbol $d \in \{0, \dots, D-1\}$ raises the TX start frequency by $F[d]$ against an unshifted RX \ac{LO}, shifting the beat downward by $\Delta k_d = F[d]\,N_s/F_s$ bins below $k_{\mathrm{p}}$ and placing the lowest slot at $k_{\mathrm{p}} - \Delta k_{D-1}$, as shown in Fig.~\ref{fig:sync0.2}. To keep the entire ladder inside $\mathcal{B}$, the target pilot bin $k^{*}$ must satisfy $k^{*} - \Delta k_{D-1} \geq k_{\mathrm{lo}}$ and $k^{*} \leq k_{\mathrm{hi}}$, yielding a feasible target ramp offset
\begin{equation}
\label{eq:sync_target}
\tau^{*} = \frac{F_s}{N_s K}\,k^{*}, \qquad k_{\mathrm{lo}} + \Delta k_{D-1} \leq k^{*} \leq k_{\mathrm{hi}}.
\end{equation}
For instance, in our 64-\ac{FSK} ladder with $\Delta k_{63} = 88.6$ bins and $\mathcal{B} = [4, 116]$, $k^{*}$ lies between $92.6$ and $116$ bins, \ie $\tau^{*}$ lies between \SI{241}{\nano\second} and \SI{302}{\nano\second}. The goal of synchronization is to adjust the RX trigger offset $\Delta\tau$ so that the total ramp offset $\tau_l = \tau_{\mathrm{comm}} + \Delta\tau + \eta l T$ remains within the allowable $\tau^{*}$ range across every frame. 
To this end, we design a two-phase synchronization scheme (Algorithm~\ref{alg:sync}), detailed as follows:
\begin{algorithm}[t]
\caption{Two-phase synchronization at the RX}
\footnotesize
\label{alg:sync}
\begin{algorithmic}[1]
\INPUT listening time $T_{\mathrm{listen}}$, target offset $\tau^{*}$
\State Set the chirp at $f_{\mathrm L}$ and listen for $T_{\mathrm{listen}}$
\State Estimate the frame start $\hat{x}$ and drift $\hat{\varepsilon}$ from the blips
\State Correct the frame period by $\hat{\varepsilon}$ and shift the frame start by $\hat{x}$
\State Switch to the communication chirp and initialize $s$ from $\hat{x}$, aiming slightly below $\tau^{*}$
\While{the pilot beat is found in $\mathcal{B}$}
  \State Measure $\hat{\tau}_n$ from the pilot line and set $u_n = \hat{\tau}_n + s_n$
  \State Fit a line to the recent $u_n$, predict $\hat{u}$, and set $s \leftarrow \hat{u} - \tau^{*}$
\EndWhile
\State Restart from line 1
\end{algorithmic}
\end{algorithm}

\parab{Coarse frame alignment.} The first phase aligns the two frames at microsecond level. Specifically, the RX listens at a fixed frequency $f_{\mathrm L}$ inside the TX sweep band. Each TX chirp crosses $f_{\mathrm L}$ once at $t_{\mathrm L} = (f_{\mathrm L} - f_c)/K$ after its ramp start, leaving a short blip in the RX samples (Fig.~\ref{fig:sync1.1}). These blips yield three timing parameters. First, a blip at time $b$ indicates a TX ramp start at $b - t_{\mathrm L}$, establishing the TX chirp timing. Second, blips occur only during active TX chirps and vanish in idle gaps, so the first blip of each burst marks the TX frame start $\hat{x}$. Third, the linear slope of $\hat{x}$ over the listening time $T_{\mathrm{listen}}$ gives the per-frame clock drift $\hat{\varepsilon}$. The RX then adjusts its frame period by $\hat{\varepsilon}$ to stop the drift and shifts its frame start by $\hat{x}$ to align both frames within microseconds.

\parab{Fine chirp alignment and tracking.} The second phase aligns the chirps at the nanosecond level and holds the ramp offset at $\tau^{*}$. Specifically, the RX switches to the communication chirp, which matches the TX slope so that TX pilots generate beats. It then controls the ramp offset via its pre-frame idle time $s$, which shifts all ramps in the frame. At the switch, the RX initializes $s$ from the coarse frame start $\hat{x}$ to target $\tau^{*}$. However, coarse timing leaves a residual error, below \SI{50}{\nano\second} in our experiments (Fig.~\ref{fig:eval_sync.2}). To keep the pilot beat inside $\mathcal{B}$, the RX aims slightly below $\tau^{*}$ at the switch, and then uses a pilot-driven closed loop to remove this switch offset. In each frame $n$, the pilot line $\bar{k}(l)$ (\S\ref{sec:design:beat}) gives the pilot bin $\bar{k}_n$ at mid-frame, and thus the current offset $\hat{\tau}_n = F_s\,\bar{k}_n/(N_s K)$ as in \eqref{eq:sync_target}. Next, $u_n = \hat{\tau}_n + s_n$ isolates the uncompensated clock drift. The RX fits a line to the recent $u_n$, predicts the next-frame drift $\hat{u}$, and updates $s \leftarrow \hat{u} - \tau^{*}$. In this way, the idle time $s$ updated in every frame determines the per-frame trigger offset $\Delta\tau$ in \eqref{eq:comm_if}, which keeps the ramp offset within \SI{20}{\nano\second} of $\tau^{*}$ in $99.97$\,\% of the frames (Fig.~\ref{fig:sync1.2}).

\begin{figure}[t]
    \centering
    \input{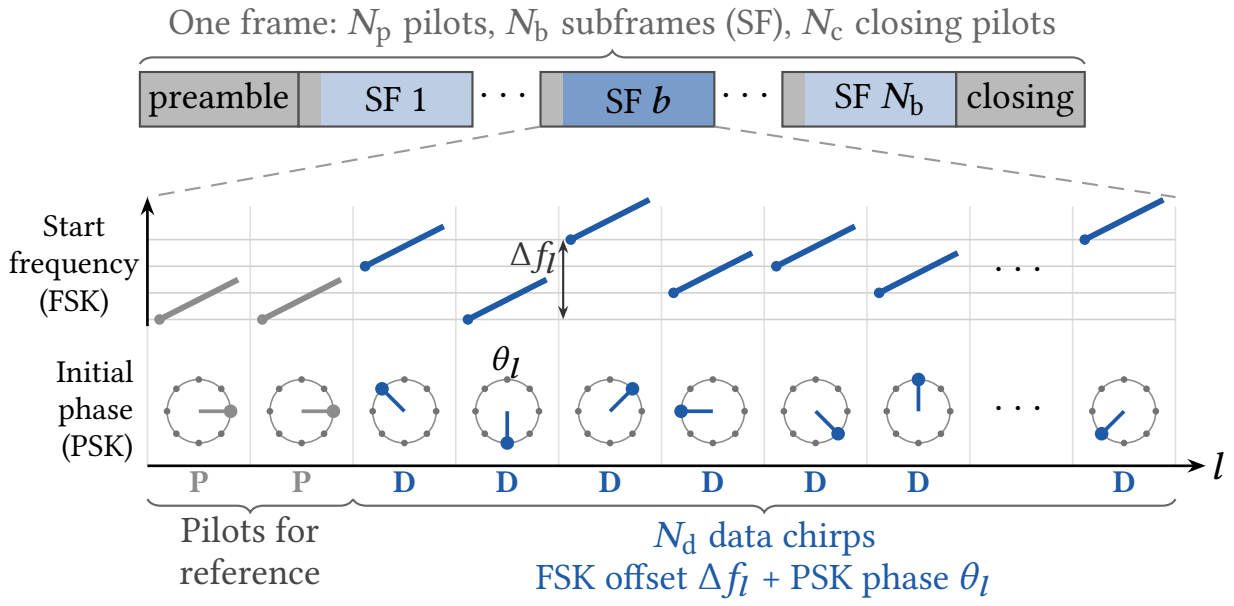}
    \vspace{-4mm}
    \caption{Hierarchical frame structure of \sysname.}
    \label{fig:3.1.2}
    \vspace{-1mm}   %
\end{figure}%

\vspace{-2mm}   %

\subsection{Frame Structure}
\label{sec:design:framestr}
To mitigate phase rotation and timing drift from independent \ac{LO} offsets, both synchronization and data demodulation rely on the TX's hierarchical frame structure. As shown in Fig.~\ref{fig:3.1.2}, each frame begins with a preamble of $N_{\mathrm p}$ consecutive pilot chirps, followed by $N_{\mathrm b}$ subframes and $N_{\mathrm{c}}$ closing pilots. Each subframe is composed of $2$ paired pilot chirps and $N_{\mathrm d}$ data chirps, \ie $N_{\mathrm{sf}} = N_{\mathrm d} + 2$ chirps. Across a frame of $L = N_{\mathrm p} + N_{\mathrm b} N_{\mathrm{sf}} + N_{\mathrm{c}}$ chirps, we index the preamble as subframe $0$ (with pilot chirp index $l = 0, \dots, N_{\mathrm p}-1$), the chirps in subframe $b \in \{1, \dots, N_{\mathrm b}\}$ as $l = N_{\mathrm p} + (b-1) N_{\mathrm{sf}} + p$ with local position $p \in \{0, 1\}$ for the paired pilots and $p \in \{2, \dots, N_{\mathrm{sf}}-1\}$ for the data chirps, and the final closing pilot chirp indices ($l = L-N_{\textrm{c}}, \dots, L-1$) for the closing pilots. All pilot chirps are unmodulated and serve as both the phase and the frequency reference for data demodulation. Specifically, the preamble anchors the frame start and frequency reference, while the paired pilots in each subframe capture local per-chirp phase drift to provide a nearby reference for data demodulation. Distributed across the frame, these pilots also enable the RX to track clock drift and maintain synchronization with TX. This hierarchical frame structure serves as the backbone of the proposed multi-stage demodulation specified next. 
\vspace{-2mm}   %
\subsection{Beat Tracking}
\label{sec:design:beat}
Once synchronization confines the signal to $\mathcal{B}$, the beat tracking module follows intra-frame peak shifts across bins to locate the \ac{IF} peak of every chirp and decide its \ac{FSK} symbol.%
\label{sec:overview:frame}

\begin{figure}[t]
    \centering
    \subcaptionbox{4-\ac{PSK}\label{fig:p1_slide_psk}}{%
        \includegraphics[width=0.36\columnwidth]{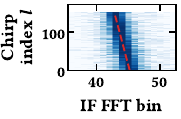}%
    }\hfill
    \subcaptionbox{8-\ac{FSK}\label{fig:p1_slide_fsk}}{%
        \includegraphics[width=0.29\columnwidth]{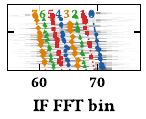}%
    }\hfill
    \subcaptionbox{8-\ac{FSK}\label{fig:p1_line}}{%
        \includegraphics[width=0.34\columnwidth]{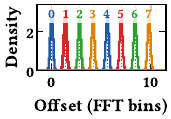}%
    }
    \vspace{-4mm}
    \caption{Beat tracking on the \ac{OTA} synchronized link.}
    \label{fig:p1_track}
    \vspace{-3mm}
\end{figure}

\parab{Dynamic peak search.} To demodulate the \ac{FSK} symbols, we need to track the beat peak of data chirps for \ac{IF} frequency \eqref{eq:freqmodel}, which shifts across range bins over time due to the frequency slide (a) and \ac{FSK} keying $\Delta f_l$ (Fig.~\ref{fig:p1_slide_psk}). To address this issue, we start by locating the start of a frame, i.e., the pilots in preambles. Since these pilots are unmodulated and experience negligible drift over the short preamble, we can anchor the start of a frame at the strongest preamble peak:
\begin{equation}
\label{eq:anchor}
k_{\mathrm a} = \arg\max_{k \in \mathcal{B}}\; \sum_{l=0}^{N_{\mathrm{p}}-1} \bigl|X_l[k]\bigr|,
\end{equation}
where $\{X_l[k]\}_{k=0}^{N_s-1}$ denote the 1D-\ac{FFT} of chirp $l$. Anchored at $k_{\mathrm a}$, we next track every pilot in the frame. Since the peaks of pilots depart from $k_{\mathrm a}$ solely due to the frequency slide (a) in \eqref{eq:freqmodel}, this drift stays within $K\eta_{\max} T N_s (L-1)/F_s$ bins over a frame of $L$ chirps, where $\eta_{\max}$ is the maximum clock skew and can be measured offline as in Fig.~\ref{fig:3.3.1}. We thus locate the integer peak of pilot $l$ as
\begin{equation}
\label{eq:pilotwin}
k_l = \arg\max_{|k - k_{\mathrm a}| \le W} \bigl|X_l[k]\bigr|, \quad W = \frac{K\eta_{\max} T N_s (L-1)}{F_s}.
\end{equation}
With the integer pilot peaks $\{k_l\}$ found, we fit a line across them to cancel the unknown beat offset $\nu$ and the frequency slide (a) in \eqref{eq:freqmodel}. To avoid bin quantization error in this fit, we first refine each integer peak $k_l$ to sub-bin precision via parabolic interpolation:
\begin{equation}
\label{eq:p1sub}
\hat{k}_l = k_l + \frac{L_{-1} - L_{1}}{2\,(L_{-1} - 2L_{0} + L_{1})}, \quad L_i \triangleq \ln|X_l[k_l+i]|.   %
\end{equation}
Given $\{\hat{k}_l\}$, we can fit a pilot reference line $\bar{k}(l)$ to cancel $\nu$ and the slide (a), isolating the \ac{FSK} shift of each data chirp. Moreover, we can also extract the clock skew $\hat{\eta}$ from the slope of $\bar{k}(l)$, which is given as $\hat{\eta} = -\frac{F_s}{N_s K T}\,\frac{d\bar{k}}{dl}$.%

\parab{\ac{FSK} decoding.} Each \ac{FSK} symbol is then decided relative to the pilot line $\bar{k}(l)$. Specifically, the candidate bins of chirp $l$ are $\bar{k}(l) - \Delta k_d$, where $\Delta k_d$ is the predefined bin offset of symbol $d$, and the symbol is decided as the candidate with the maximum energy (Fig.~\ref{fig:p1_slide_fsk}):
\begin{equation}
\label{eq:p1fsk}
\hat{d}_l = \arg\max_{d} \bigl|X_l\bigl[\operatorname{round}(\bar{k}(l) - \Delta k_d)\bigr]\bigr|.
\end{equation}
On a joint 8-\ac{PSK} 8-\ac{FSK} capture of the \ac{OTA} synchronized link, the beat tracking module can reduce the \ac{FSK} \ac{SER} from \SI{53.8}{\percent} of the vanilla demodulator (\S\ref{sec:background}) to \SI{0.00}{\percent} (Fig.~\ref{fig:p1_line}).

\vspace{-2mm}   %
\subsection{Phase Recovery}
\label{sec:design:phase}
Given the tracked peak and the \ac{FSK} symbol of every chirp, the phase recovery module reads the \ac{IF} phase at the peak and removes the frame constant, the phase debt and the clock drift, leaving only the \ac{PSK} symbol and static offsets.

\begin{figure*}[t]
    \centering
    \begin{minipage}[b]{0.485\textwidth}
        \centering
        \subcaptionbox{Debt vs \ac{FSK} symbol\label{fig:4.1.1}}{%
            \includegraphics[width=0.49\linewidth]{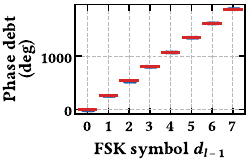}%
        }\hfill
        \subcaptionbox{Symbol $0$, before / after\label{fig:4.1.4}}{%
            \includegraphics[width=0.49\linewidth]{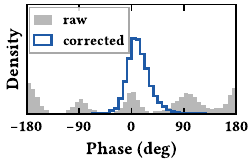}%
        }
        \vspace{-4mm}
        \caption{Phase debt on the soft-synchronized link.}
        \label{fig:4.1}
    \end{minipage}\hfill
    \begin{minipage}[b]{0.485\textwidth}
        \centering
        \subcaptionbox{Sinusoidal perturbation\label{fig:5.3.1}}{%
            \includegraphics[width=0.49\linewidth]{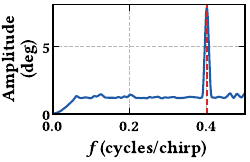}%
        }\hfill
        \subcaptionbox{Fitted tone and residuals\label{fig:5.3.2}}{%
            \includegraphics[width=0.49\linewidth]{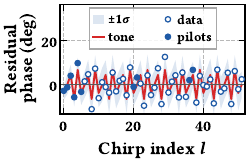}%
        }
        \vspace{-3mm}
        \caption{Sinusoidal perturbation of the chirp phases.}
        \label{fig:5.3}
    \end{minipage}
    \vspace{-3mm}
\end{figure*}

\parab{Bracket pilot differential and phase debt.} 
Given the tracked peak $k_l$ of chirp $l$ in \S\ref{sec:design:beat}, we can obtain its \ac{IF} phase $\hat{\Phi}_l = \angle X_l[k_l]$. Let $l^{-}$ and $l^{+}$ be the two pilots enclosing subframe $b$, \ie position $1$ of subframe $b$ and position $0$ of subframe $b+1$. The \ac{IF} phase of each data chirp is measured against the pilot before it, \ie $\hat{\Phi}_l - \hat{\Phi}_{l^-}$, which cancels the random frame constant (b) in \eqref{eq:phasemodel}. The phase debt (d) accumulated between $l^-$ and $l$ is computed from the decided \ac{FSK} symbols via \eqref{eq:debt} and subtracted:
\begin{equation}
\label{eq:p2}
x_l = \mathcal{W}\Bigl\{\hat{\Phi}_l - \hat{\Phi}_{l^-} - \sum_{l^- < m < l} \Delta\psi_m\Bigr\},
\end{equation}
where $\mathcal{W}\{\cdot\}$ wraps an angle into $(-\pi,\pi]$. Beyond the \ac{GNSS}-synchronized validation in \S\ref{sec:bg:model}, we validate \eqref{eq:debt} again under the \ac{OTA} synchronization of \sysname (Fig.~\ref{fig:4.1}), \ie without \ac{GNSS}, using a pure 8-\ac{FSK} frame.

\parab{Paired-pilot unwrapping and tone removal.} We next cancel the clock drift (c) by interpolating across the two bracket pilots $l^-$ and $l^+$. Over the $G = N_{\mathrm{sf}}-1$ chirps between them, the wrapped drift is $y_b = \mathcal{W}\{\hat{\Phi}_{l^+} - \hat{\Phi}_{l^-} - \sum_{l^- < m < l^+}\Delta\psi_m\}$. However, the \SI{77}{\giga\hertz} carrier drifts by multiple $2\pi$ turns per subframe, creating phase-wrapping ambiguity. To resolve this ambiguity, we exploit the paired pilots. Because two adjacent pilots carry the same phase debt and no symbol, their phase difference captures only the per-chirp drift $\psi_f \triangleq 2\pi f_c\,\eta\, T$, which we estimate by averaging all pilot pairs $\mathcal{P}_f$ across the frame:
\begin{equation}
\label{eq:psi}
\hat{\psi}_f = \angle \frac{1}{|\mathcal{P}_f|}\sum_{(l+1,\,l)\in\mathcal{P}_f} \exp\bigl\{j(\hat{\Phi}_{l+1}-\hat{\Phi}_l)\bigr\},
\end{equation}
We then unwrap the subframe drift as $\tilde{y}_b = G\hat{\psi}_f + \mathcal{W}\{y_b - G\hat{\psi}_f\}$ and interpolate it across the subframe:
\begin{equation}
\label{eq:p3}
\hat{\vartheta}_l = \mathcal{W}\!\left\{x_l - \frac{p-1}{G}\tilde{y}_b\right\}.
\end{equation}
After removing this drift, we observe a residual single-tone perturbation across chirps (Fig.~\ref{fig:5.3.1}). We model it as $u_l = A_f\cos(2\pi f_u l + \chi_f)$ with an offline-calibrated frequency $f_u$, fit $A_f$ and $\chi_f$ per frame via least squares on the paired-pilot residuals $\hat{\Phi}{l+1}-\hat{\Phi}_l - \hat{\psi}_f$ (Fig.~\ref{fig:5.3.2}), and subtract $u_l$ from $\hat{\Phi}_l$ before \eqref{eq:p2}. Finally, since unmodulated pilots cannot observe the slot drift (f), we compensate it using the pilot-line clock skew $\hat{\eta}$ and the decided symbol $\hat{d}_l$:
\begin{equation}
\label{eq:slotdrift}
\hat{\vartheta}_l \leftarrow \mathcal{W}\bigl\{\hat{\vartheta}_l + 2\pi F[\hat{d}_l]\,\hat{\eta}\,lT\bigr\}.
\end{equation}

\vspace{-2mm}   %
\subsection{Calibration and Refinement}
\label{sec:design:calib}
With the clock-induced terms removed, the calibration and refinement module eliminates the remaining hardware errors and decodes the \ac{PSK} symbols. It also enables concurrent radar sensing at the TX using the same modulated chirps.

\begin{figure*}[t]
    \centering
    \begin{minipage}[b]{0.395\textwidth}
        \centering
        \subcaptionbox{Slot constant $\gamma[d]$\label{fig:p4_gamma}}{%
            \includegraphics[width=0.49\linewidth]{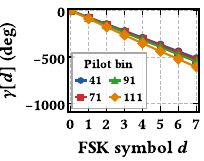}%
        }\hfill
        \subcaptionbox{Shifter error $e[c]$\label{fig:p4_shifter}}{%
            \includegraphics[width=0.49\linewidth]{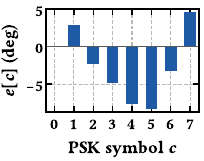}%
        }
        \vspace{-4mm}
        \caption{Offline calibration tables.}
        \label{fig:p4_tables}
    \end{minipage}\hfill
    \begin{minipage}[b]{0.595\textwidth}
        \centering
        \subcaptionbox{Calibrated 8-\ac{PSK}\label{fig:calib.1}}{%
            \includegraphics[width=0.325\linewidth]{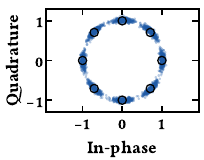}%
        }\hfill
        \subcaptionbox{Raw RD map\label{fig:calib.2}}{%
            \includegraphics[width=0.325\linewidth]{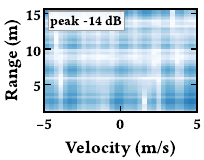}%
        }\hfill
        \subcaptionbox{De-rotated RD map\label{fig:calib.3}}{%
            \includegraphics[width=0.325\linewidth]{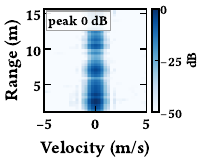}%
        }
        \vspace{-3mm}
        \caption{Calibration and modulation-aware sensing.}
        \label{fig:calib}
    \end{minipage}
    \vspace{-3mm}
\end{figure*}

\parab{Offline calibration.} After the phase recovery in \S\ref{sec:design:phase}, $\hat{\vartheta}_l$ still contains the slot constant (e) in \eqref{eq:phasemodel}. Since the synchronization holds the ramp offset at $\tau^{*}$ (\S\ref{sec:design:sync}), term (e) reduces to a fixed phase $-2\pi F[d]\,\tau^{*}$ for each \ac{FSK} symbol $d$. In practice, the phase of each slot is further shifted by the \ac{IF} filter, whose phase response varies with the beat frequency and thus differs from slot to slot, and also with the pilot bin (Fig.~\ref{fig:p4_gamma}). Rather than modeling the two effects separately, we measure their sum as a per-slot table $\gamma[d]$ with $\gamma[0] = 0$ at the target offset $\tau^{*}$ of each modulation. Similarly, the TX phase shifter does not output the exact commanded phase, leaving a per-symbol error $e[c]$ with $e[0] = 0$ (Fig.~\ref{fig:p4_shifter}). Since both tables remain static across frames, we measure them once offline. We then subtract $\gamma[\hat{d}_l]$ from each phase reading using the decided \ac{FSK} symbol, \ie $\hat{\vartheta}'_l = \mathcal{W}\{\hat{\vartheta}_l - \gamma[\hat{d}_l]\}$, and embed $e[c]$ into the reference constellation for \ac{PSK} decoding.%

\parab{\ac{PSK} decoding.} After the calibration, a small offset $\alpha_b$ and tilt $\beta_b$ still remain in each subframe, since the two bracket pilots used in \eqref{eq:p3} carry phase noise themselves. The calibrated phase of data chirp $l$ is thus
\begin{equation}
\label{eq:refmodel}
\hat{\vartheta}'_l = \theta_l + e[c_l] + \alpha_b + \beta_b\,\frac{p-1}{G} + n_l,
\end{equation}
where $n_l$ is the phase noise. Since every valid \ac{PSK} symbol lies on the discrete constellation, we use the constellation as a prior and estimate $(\hat{\alpha}_b, \hat{\beta}_b)$ blindly with a \ac{MAP} fit that marginalizes over all constellation points:
\begin{equation}
\label{eq:map_extend}
(\hat{\alpha}_b,\hat{\beta}_b) = \arg\max_{\alpha,\beta} \sum_{l\in b}\log\sum_{c}
e^{\kappa\cos\Delta\phi_l(c;\alpha,\beta)} - \tfrac{\alpha^2}{2\sigma_\alpha^2}-\tfrac{\beta^2}{2\sigma_\beta^2},   %
\end{equation}
where $\Delta\phi_l(c;\alpha,\beta) = \hat{\vartheta}'_l-\alpha-\beta\tfrac{p-1}{G}-c\Delta\theta-e[c]$ is the distance to constellation point $c$, $\kappa = 1/\sigma_{\mathrm{r}}^2$ comes from the calibrated phase noise variance $\sigma_{\mathrm{r}}^2$, and the last two terms penalize large offsets with prior variances $\sigma_\alpha^2$ and $\sigma_\beta^2$ measured offline. Finally, as shown in Fig.~\ref{fig:calib.1}, each \ac{PSK} symbol is decided as the nearest constellation point after removing the fitted offset and tilt.   %

\parab{Modulation-aware sensing.} In addition to communication, the TX senses with the same modulated chirps. Since the TX de-chirps its own echoes, the \ac{FSK} offset and the phase debt cancel, and the range estimate is unaffected by the data, as shown in \eqref{eq:ssIF}. However, the shifter phase $\theta_l$ of each chirp and a small \ac{FSK} phase $2\pi\Delta f_l\tau_{\mathrm{sen}}$ that grows with range still remain, which break the chirp-to-chirp coherence needed for velocity and angle estimation. To address this issue, since the TX knows the symbols it sent, it rotates the 1D-\ac{FFT} output $X_l[k]$ of each echo chirp $l$ back by the calibrated shifter phase plus the \ac{FSK} phase at the range of bin $k$:
\begin{equation}
\label{eq:derot}
\tilde{X}_l[k] = X_l[k]\,\exp\bigl\{ j\bigl(\theta_l + 2\pi \Delta f_l \tau_k\bigr) \bigr\}, \quad \tau_k = \frac{k F_s}{N_s K}.
\end{equation}
As a result, the de-rotation restores the range-Doppler (RD) map of a modulated frame, as shown in Figs.~\ref{fig:calib.2} and~\ref{fig:calib.3}.

\vspace{-3mm}   %
\section{Evaluation}
\label{sec:eval}

\subsection{Implementation and Setup}
\label{sec:eval:impl}
\begin{figure}[t]
    \tikzset{plab/.style={fill=white, fill opacity=0.85, text opacity=1, inner sep=1pt, rounded corners=1pt,
        font=\fontsize{6}{6.5}\selectfont\bfseries, align=center}, parr/.style={-stealth, line width=0.7pt, black, shorten <=0.5pt}, rbox/.style={draw=#1, line width=0.9pt}, rlab/.style={plab, text=#1}}
    \centering
    \subcaptionbox{\ac{ISAC} unit\label{fig:impl.1}}{%
        \begin{tikzpicture}
            \node[anchor=south west, inner sep=0] (im) at (0,0) {\includegraphics[width=0.345\columnwidth]{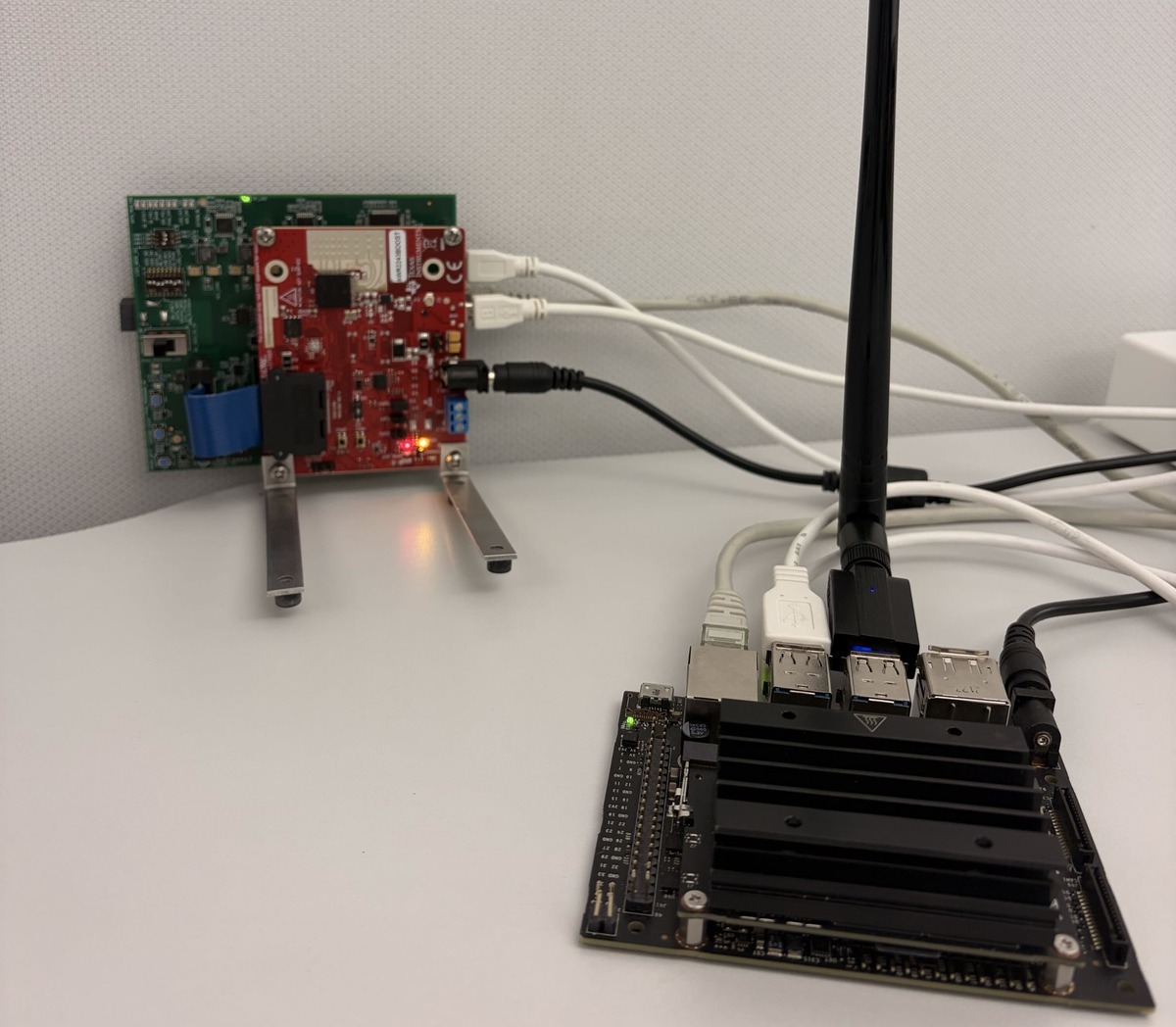}};
            \useasboundingbox (im.south west) rectangle (im.north east);   %
            \begin{scope}[x={(im.south east)}, y={(im.north west)}]
                \node[plab] (n) at (0.34,0.92) {DCA1000EVM}; \draw[parr] (n) -- (0.152,0.724);
                \node[plab] (n) at (0.22,0.38) {mmWave\\radar}; \draw[parr] (n) -- (0.306,0.591);
                \node[plab] (n) at (0.25,0.12) {Jetson}; \draw[parr] (n) -- (0.541,0.194);
            \end{scope}
        \end{tikzpicture}%
    }\hfill
    \subcaptionbox{Field setup\label{fig:impl.2}}{%
        \begin{tikzpicture}   %
            \node[anchor=south west, inner sep=0] (im) at (0,0) {\includegraphics[width=0.624\columnwidth]{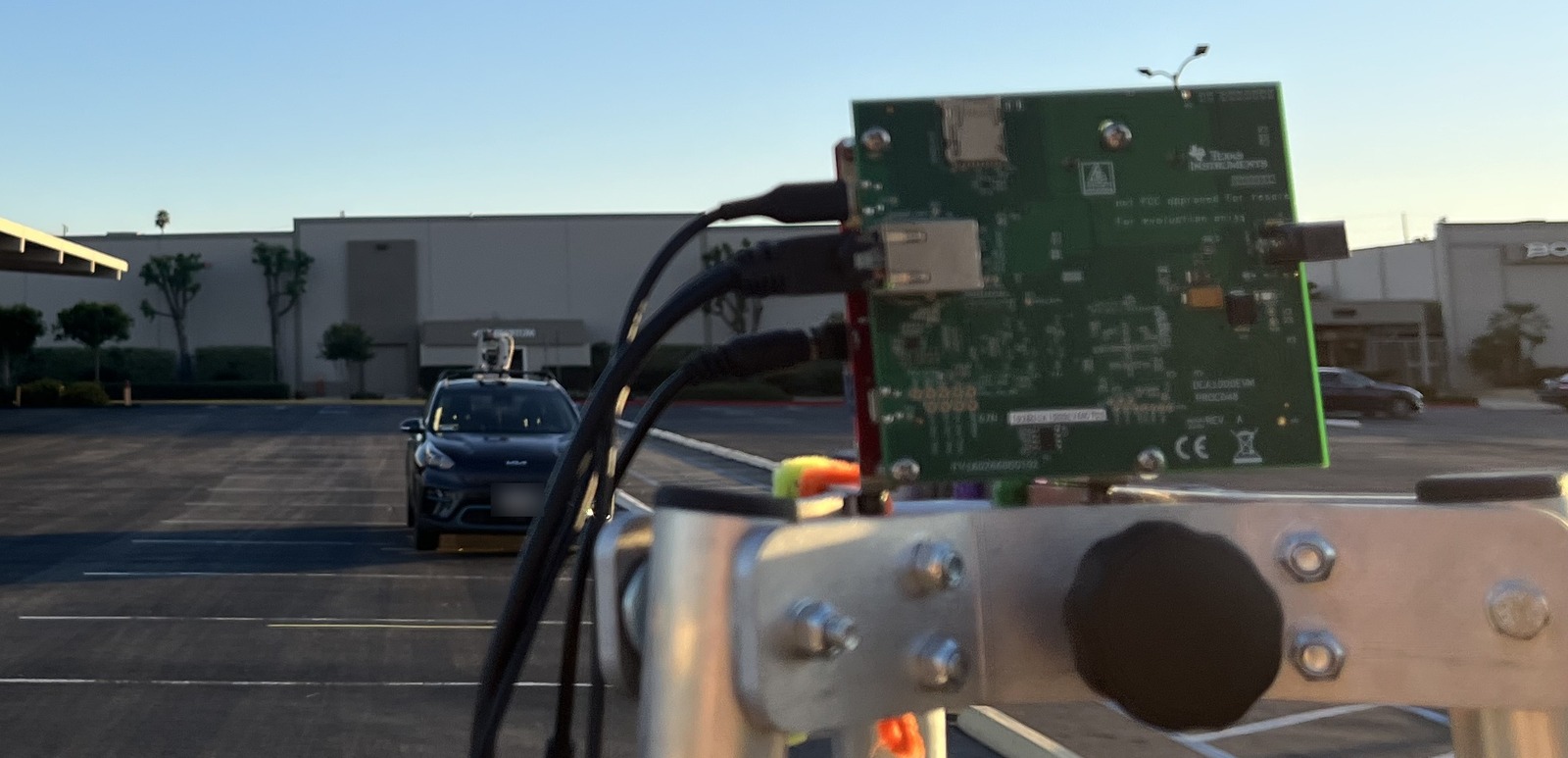}};
            \useasboundingbox (im.south west) rectangle (im.north east);
            \begin{scope}[x={(im.south east)}, y={(im.north west)}]
                \draw[rbox=ckred] (0.532,0.355) rectangle (0.853,0.897); \node[rlab=ckred, anchor=east] at (0.515,0.80) {TX radar};
                \draw[rbox=ckblue] (0.297,0.493) rectangle (0.333,0.581); \node[rlab=ckblue] at (0.315,0.665) {RX radar};
            \end{scope}
        \end{tikzpicture}%
    }
    \vspace{-4mm}
    \caption{Implementation of \sysname.}
    \label{fig:impl}
    \vspace{-3mm}
\end{figure}

\noindent\textbf{ISAC unit and evaluation field.} As shown in Fig.~\ref{fig:impl.1}, we implement each \sysname unit with a TI AWR2243BOOST radar as the \SI{77}{\giga\hertz} front-end, a TI DCA1000EVM capture card that streams the raw \ac{IF} samples, and an NVIDIA Jetson Orin Nano that controls the radar. On the Jetson, we modify TI's official control API with a lightweight controller in C, which runs the synchronization module in real time. The controller also packs the per-chirp \acp{LUT} of up to four frames into a single transfer. This reduces the loading time of a $152$-byte frame \ac{LUT} into the TX from \SI{27.5}{\milli\second} (with TI's software) to \SI{4.0}{\milli\second}, which carries new symbols to the air much faster. As shown in Fig.~\ref{fig:impl.2}, the evaluation field consists of a TX fixed at the roadside to emulate an \ac{RSU} and a RX mounted on a vehicle. 

\noindent\textbf{\ac{FMCW} signal parameters.} Both radars adopt a chirp slope of $K = \SI{29.98}{\mega\hertz/\micro\second}$ starting from \SI{77}{\giga\hertz}, a chirp period of $T = \SI{25}{\micro\second}$, and $N_s = 128$ \ac{IF} samples at $F_s = \SI{10}{\mega\hertz}$. The \ac{PSK} symbols are set by the 6-bit phase shifter of the TX with a step of $5.625^\circ$, and adjacent \ac{FSK} slots are spaced by \SI{109.9}{\kilo\hertz}. 
For the hierarchical frame structure, we adopt a \SI{5}{\milli\second} frames of $N_{\mathrm p} = 4$ preamble pilots, $N_{\mathrm b} = 9$ subframes with $N_{\mathrm d} = 14$ data chirps each, and $N_{\mathrm c} = 4$ closing pilots, \ie $152$ chirps per frame. 

\parab{Baseline.} We compare \sysname (CV) with RadarCom~\cite{wei2026radarcom} (RC), the state-of-the-art \ac{ISAC} system on the same family of \ac{COTS} radars. RadarCom adopts a differential \ac{FSK} modulation where symbols are encoded in the frequency gap between a reference chirp and a data chirp. Since its code is not public, we re-implement it on our units with the parameters of its prototype, \ie $128$ chirps per \SI{101.6}{\milli\second} frame and $1024$ samples per chirp.

\parab{Communication metrics.} We evaluate the communication with three rates. First, the peak rate $R_{\mathrm{peak}} = {N_{\mathrm b} N_{\mathrm d} (N + M)/P}$ is the capacity of the frame structure, \ie the rate at which the frames carry symbols, where $P$ is the frame period, and $N$ and $M$ are the \ac{PSK} and \ac{FSK} bits per chirp. Second, the live rate is the rate at which new payload actually leaves the TX. Before a new payload is transmitted, the host must write it into the per-chirp \acp{LUT} of the TX.
Each write is a control message carrying $B_{\mathrm{msg}}$ payload bytes with latency $t_{\mathrm{msg}}$, giving a host write budget of $b_{\mathrm{LUT}} B_{\mathrm{msg}}/t_{\mathrm{msg}}$, where $b_{\mathrm{LUT}}$ is the number of payload bits per \ac{LUT} byte. Bounded by both the frame structure and this write budget, the live rate is $R_{\mathrm{live}} = \min\{R_{\mathrm{peak}},\, b_{\mathrm{LUT}} B_{\mathrm{msg}}/t_{\mathrm{msg}}\}$. Third, the effective rate $R_{\mathrm{eff}} = {R_{\mathrm{live}} (1 - \mathrm{SER})}$ is the rate of new symbols that the RX decodes correctly.   %
We also report the \ac{PSK} phase error and the \ac{SER} of each modulation. Specifically, the phase error is the root mean square deviation (in degrees) of the received \ac{PSK} phase from the transmitted constellation point, and a symbol error occurs whenever this deviation exceeds half the \ac{PSK} step, \eg $22.5^\circ$ for 8-\ac{PSK}. We split each run into windows of $50$ frames (\SI{0.25}{\second}) and compute the metrics per window.

\parab{Sensing metrics.} For sensing at the TX, we evaluate both the target detection and the parameter estimation. For the detection, a detection of a modulated frame is matched to a reference target if their range and velocity differ by less than \SI{0.8}{\meter} and \SI{1.0}{\meter/\second}, respectively. A matched detection is a true positive (TP), an unmatched detection is a false positive (FP), and an unmatched reference target is a false negative (FN). We then adopt the F1 score, \ie the harmonic mean of the precision ($\mathrm{Pre}$) and the recall ($\mathrm{Rec}$):
\begin{equation}
\label{eq:f1}
F_1 = \frac{2\,\mathrm{Pre}\cdot\mathrm{Rec}}{\mathrm{Pre} + \mathrm{Rec}}, \quad \mathrm{Pre} = \frac{\mathrm{TP}}{\mathrm{TP} + \mathrm{FP}}, \quad \mathrm{Rec} = \frac{\mathrm{TP}}{\mathrm{TP} + \mathrm{FN}}.
\end{equation}
For the estimation, we adopt the \ac{MAE} of the range and angle between the matched detections and their reference targets, as well as of the velocity when the RX drives. We compute the sensing metrics over windows of $20$ frames.

\noindent\textbf{Evaluation method.} We organize the evaluation in four parts. First, we park the RX \SI{20}{\meter} in front of the TX to examine the end-to-end performance (\S\ref{sec:eval:e2e}). There, we compare the impact of modulations on the performance of \sysname, which is then compared with the benchmark method. Moreover, we also examine if the incorporation of communication symbols will affect the sensing capability of the TX. Second, we test the sensitivity of both systems to the road conditions (\S\ref{sec:eval:deploy}), \ie the distance between the two vehicles from \SI{10}{\meter} to \SI{60}{\meter}, multiple objects in the scene, and the mobility of the RX driving toward the TX at \SIrange{4}{20}{\kilo\meter/\hour}. Third, we evaluate the effectiveness of the synchronization module (\S\ref{sec:eval:sync}), \ie its success rate and sync time, the impact of the listening time, and how long the link holds and how fast it resynchronizes. Finally, we ablate the multi-stage demodulator (\S\ref{sec:eval:ablation}). For all sensing evaluations, the TX alternates between modulated (ISAC) frames and plain \ac{FMCW} (REF) frames. We interpolate detections from adjacent REF frames to each ISAC frame's timestamp as reference targets. As a baseline, we apply the same interpolation to each REF frame to establish the error floor caused by estimation noise and inter-frame scene changes. Both radars warm up for \SI{60}{\second} before each run. The demodulator and the sensing pipeline run offline on the recorded samples.

\begin{figure*}[t]
    \centering
    \subcaptionbox{Effective (\tikz[baseline=-0.6ex]\draw[line width=1.1pt] (0,0) -- (0.9em,0);), peak (\tikz[baseline=-0.6ex]\draw[line width=1.1pt, dotted] (0,0) -- (0.9em,0);)\label{fig:eval_static.1}}[0.255\textwidth]{%
        \includegraphics[width=0.245\textwidth]{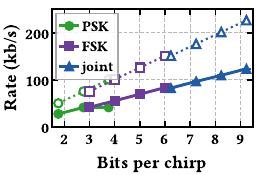}%
    }\hfill
    \subcaptionbox{Phase error and \ac{SER}\label{fig:eval_static.4}}{%
        \includegraphics[width=0.245\textwidth]{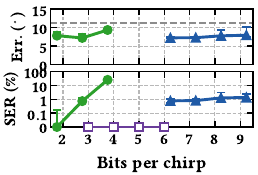}%
    }\hfill
    \subcaptionbox{RadarCom order $Q$\label{fig:eval_static.2}}{%
        \includegraphics[width=0.245\textwidth]{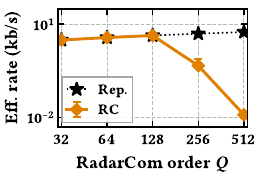}%
    }\hfill
    \subcaptionbox{8-\ac{PSK} 8-\ac{FSK} symbols\label{fig:eval_static.3}}{%
        \includegraphics[width=0.245\textwidth]{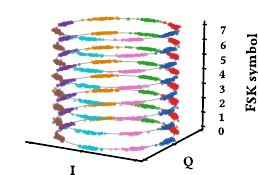}%
    }
    \vspace{-4mm}
    \caption{Static end-to-end performance at \SI{20}{\meter}.}
    \label{fig:eval_static}
    \vspace{-3mm}
\end{figure*}%

\vspace{-2mm}   %
\subsection{End-to-end Performance}
\label{sec:eval:e2e}
With the RX parked \SI{20}{\meter} in front of the TX, we first compare the communication of $11$ modulations, \ie 4-, 8- and 16-\ac{PSK}, 8- to 64-\ac{FSK}, and 8-\ac{PSK} jointly with 8- to 64-\ac{FSK}. We then compare \sysname with RadarCom in both communication rate and sensing fidelity.

\parab{Communication rate.} As shown in Fig.~\ref{fig:eval_static.1}, the effective rate grows with the bits per chirp, except for 16-\ac{PSK}. Although the 6-bit phase shifter could realize up to 64-\ac{PSK}, 16-\ac{PSK} already fails with an \ac{SER} of $25.3$\,\% (Fig.~\ref{fig:eval_static.4}), since its decision margin of $11.25^\circ$ approaches its phase error of $9.4^\circ$. As a result, its effective rate ($41.6$\,kb/s) is no higher than that of 8-\ac{PSK} ($41.4$\,kb/s). Instead, adding \ac{FSK} bits on top of 8-\ac{PSK} keeps raising the rate, and the joint 8-\ac{PSK} 64-\ac{FSK} achieves the highest effective rate of $123.4$\,kb/s out of its peak rate of $226.6$\,kb/s. The difference between the two rates comes from the write budget of the live rate (\S\ref{sec:eval:impl}) rather than from decoding errors. Specifically, the host rewrites the per-chirp \acp{LUT} of the TX about $110$ times per second, while the TX sends $200$ frames per second, so the live rate settles at $125.4$\,kb/s. We stop at 64-\ac{FSK} since all $D$ slots must fit inside the clean band $\mathcal{B} = [4, 116]$ of the RX (\S\ref{sec:design:sync}). With adjacent slots spaced by $1.41$ \ac{IF} bins, $64$ slots span $89$ bins, whereas $128$ slots would span $179$ bins, far beyond the $112$ bins of $\mathcal{B}$.

\parab{Symbol demodulation.} As shown in Fig.~\ref{fig:eval_static.4}, the \ac{FSK} \ac{SER} stays at $0.00$\,\% up to $64$ slots. As a result, the \ac{SER} of each joint modulation ($0.8$--$1.4$\,\%) is dominated by its 8-\ac{PSK} symbols, which reach $0.7$\,\% alone. Meanwhile, its phase error of $7.3$--$8.1^\circ$ stays close to the $7.4^\circ$ of pure 8-\ac{PSK}. Fig.~\ref{fig:eval_static.3} further shows the joint constellation of 8-\ac{PSK} 8-\ac{FSK}, where the eight \ac{PSK} symbols remain well separated within every \ac{FSK} symbol. Thus, adding \ac{FSK} bits on top of 8-\ac{PSK} raises the rate more cheaply than a denser constellation, so we use joint 8-\ac{PSK} 64-\ac{FSK} as the default modulation in the rest of the evaluation.

\parab{Benchmark comparison.} We then compare \sysname with RadarCom in the same field. As shown in Fig.~\ref{fig:eval_static.2}, a larger $Q$ packs the RadarCom symbols closer in frequency, such that its \ac{SER} rises from $0.0$\,\% at $Q = 64$ to $99.8$\,\% at $Q = 512$. As a result, its effective rate peaks at $4.30$\,kb/s at $Q = 128$, while \sysname achieves $122.6$\,kb/s at the same spot, \ie $28\times$ higher. Up to $Q = 128$, our re-implementation reaches the rates reported in~\cite{wei2026radarcom} (``Rep'' in Fig.~\ref{fig:eval_static.2}), while at $Q = 256$ and $512$ it falls below them. Nevertheless, even the highest rate reported for RadarCom, $5.56$\,kb/s at $Q = 512$, is $22$ times lower than that of \sysname. For the rest of the evaluation, we set RadarCom to the highest $Q$ whose \ac{SER} stays below the \SI{1.5}{\percent}, \ie $Q = 64$ with $3.70$\,kb/s.

\begin{figure}[t]
    \centering
    \includegraphics[width=\columnwidth]{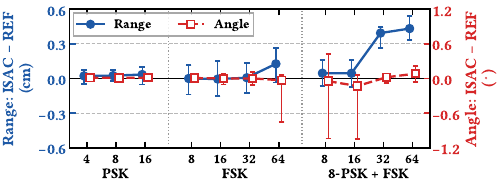}
    \vspace{-6mm}
    \caption{Sensing cost of every modulation at \SI{20}{\meter}.}
    \label{fig:eval_sense}
    \vspace{-3mm}
\end{figure}

\parab{Sensing fidelity.} We finally examine whether the modulation degrades the sensing of the TX. As shown in Fig.~\ref{fig:eval_sense}, with the modulation-aware de-rotation (\S\ref{sec:design:calib}), the range and angle \ac{MAE} of every modulation stay within $0.43$\,cm and $0.13^\circ$ of those of the REF control measured on the same windows. Without the de-rotation, every modulation with \ac{PSK} symbols loses $15.6$--$16.2$\,dB of peak power and its F1 score drops below $0.09$, while pure \ac{FSK} loses at most $5.3$\,dB. Under the default joint 8-\ac{PSK} 64-\ac{FSK}, the TX detects the targets with an F1 score of $0.905$ and a range and angle \ac{MAE} of $1.0$\,cm and $0.56^\circ$, whereas the REF control reaches an F1 score of $0.959$ and an \ac{MAE} of $0.56$\,cm and $0.48^\circ$. That is, the modulation adds only about $0.4$\,cm and $0.1^\circ$ to the error floor of a plain radar frame. Thus, the higher rate does not come at the cost of degraded sensing.%

\vspace{-2mm}   %
\subsection{Sensitivity Analysis}
\label{sec:eval:deploy}
We next evaluate \sysname under different road conditions. With the RX parked, we first vary the distance and the objects in the scene, and then let the RX drive toward the TX.%
\begin{figure}[t]
    \centering
    \subcaptionbox{Effective rate\label{fig:eval_dist.1}}{%
        \includegraphics[width=0.49\columnwidth]{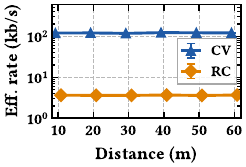}%
    }\hfill
    \subcaptionbox{\ac{SER}\label{fig:eval_dist.2}}{%
        \includegraphics[width=0.49\columnwidth]{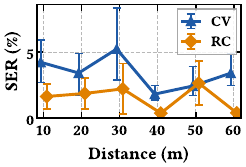}%
    }
    \vspace{-4mm}
    \caption{Communication against the distance.}
    \label{fig:eval_dist}
    \vspace{-3mm}
\end{figure}%
\begin{figure*}[t]
    \centering
    \subcaptionbox{Test scenes\label{fig:eval_sensemap.0}}{%
        \begin{tikzpicture}   %
            \tikzset{plab/.style={fill=white, fill opacity=0.85, text opacity=1, inner sep=1pt, rounded corners=1pt,
                font=\fontsize{6}{6.5}\selectfont\bfseries, align=center}, rbox/.style={draw=#1, line width=0.9pt}, rlab/.style={plab, text=#1}}
            \node[anchor=south west, inner sep=0] (im) at (0,0) {\includegraphics[width=0.235\textwidth]{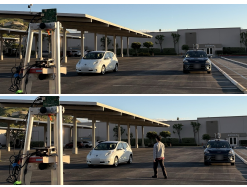}};
            \useasboundingbox (im.south west) rectangle (im.north east);
            \begin{scope}[x={(im.south east)}, y={(im.north west)}]
                \draw[rbox=ckred] (0.163,0.873) rectangle (0.235,0.961); \node[rlab=ckred, anchor=west] at (0.255,0.917) {TX radar};
                \draw[rbox=ckblue] (0.772,0.735) rectangle (0.807,0.782); \node[rlab=ckblue] at (0.789,0.826) {RX radar};
            \end{scope}
        \end{tikzpicture}%
    }\hfill
    \subcaptionbox{Vehicle only\label{fig:eval_sensemap.1}}{%
        \includegraphics[width=0.235\textwidth]{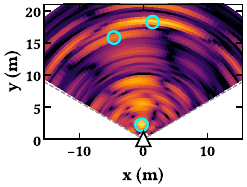}%
    }\hfill
    \subcaptionbox{Vehicle \& static person\label{fig:eval_sensemap.2}}{%
        \includegraphics[width=0.235\textwidth]{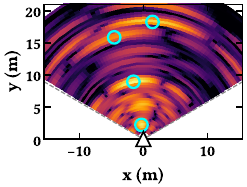}%
    }\hfill
    \subcaptionbox{Vehicle \& moving person\label{fig:eval_sensemap.3}}{%
        \includegraphics[width=0.235\textwidth]{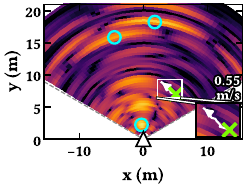}%
    }
    \vspace{-4mm}
    \caption{The test scenes of multiple objects and the top-view sensing map of one ISAC frame per scene.}
    \label{fig:eval_sensemap}
    \vspace{-3mm}
\end{figure*}%

\parab{Distance.} As shown in Fig.~\ref{fig:eval_dist}, from \SI{10}{\meter} to \SI{60}{\meter}, the effective rate of \sysname stays at $118$--$123$\,kb/s with an \ac{SER} of $1.8$--$5.2$\,\%, while that of RadarCom stays at $3.61$--$3.69$\,kb/s with an \ac{SER} of $0.4$--$2.7$\,\%. Thus, neither link is limited by the \ac{SNR} up to \SI{60}{\meter}.%

\parab{Multiple objects.} We then place another vehicle in front of the TX, alone or together with a standing or a walking pedestrian, as shown in Fig.~\ref{fig:eval_sensemap.0}. With the other vehicle alone, \sysname reaches an F1 score of $0.98$ with a range and angle \ac{MAE} of $1.2$\,cm and $0.3^\circ$, while RadarCom reaches $1.00$ with $3.0$\,cm and $0.6^\circ$. With the standing pedestrian, both systems reach an F1 score of $0.94$, while the angle \ac{MAE} of \sysname, $0.6^\circ$, is far below the $4.0^\circ$ of RadarCom, at a range \ac{MAE} of $2.7$\,cm against $1.8$\,cm. With the walking pedestrian, \sysname reaches $0.96$ with $1.9$\,cm and $0.7^\circ$, compared with $0.92$ with $2.5$\,cm and $3.7^\circ$ for RadarCom. 
Figs.~\ref{fig:eval_sensemap.1}--\ref{fig:eval_sensemap.3} further show what the TX senses in a single modulated frame of each scene, \ie its top-view map after the de-rotation and the detections of a standard 2D OS-CFAR detector. In all three scenes, the frame detects the RX vehicle at about \SI{18}{\meter} and the other vehicle at about \SI{16}{\meter}, besides a near-field return of the TX mount at about \SI{2}{\meter}. The standing pedestrian adds a static detection at about \SI{9}{\meter} in the second scene, and in the third scene the walking pedestrian is detected as a moving object and tracked over the run. The inset of Fig.~\ref{fig:eval_sensemap.3} zooms in on this pedestrian, where the white arrow is the track, and the frame measures a radial speed of \SI{0.55}{\meter/\second}. Thus, a single \ac{ISAC} frame separates and detects all targets as reliably as a plain radar frame, achieving substantially higher angle accuracy than RadarCom ($0.3^\circ$--$0.7^\circ$ vs.\ $0.6^\circ$--$4.0^\circ$) across multi-target scenes.%
\begin{figure}[t]
    \centering
    \subcaptionbox{Rate\label{fig:eval_mobile.1}}{%
        \includegraphics[width=0.49\columnwidth]{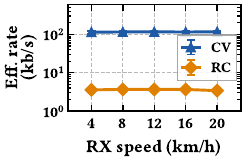}%
    }\hfill
    \subcaptionbox{Velocity error\label{fig:eval_mobile.2}}{%
        \includegraphics[width=0.49\columnwidth]{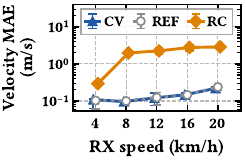}%
    }
    \vspace{-4mm}
    \caption{RX driving from \SI{60}{\meter} toward the TX.}
    \label{fig:eval_mobile}
    \vspace{-3mm}
\end{figure}%
\begin{figure*}[t]
    \centering
    \subcaptionbox{Sync time at \SI{20}{\meter}\label{fig:eval_sync.1}}{%
        \includegraphics[width=0.245\textwidth]{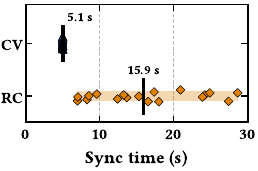}%
    }\hfill
    \subcaptionbox{Sync offset\label{fig:eval_sync.2}}{%
        \includegraphics[width=0.245\textwidth]{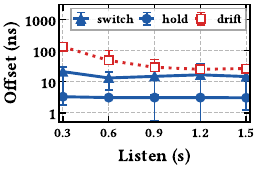}%
    }\hfill
    \subcaptionbox{Success and rate\label{fig:eval_sync.3}}{%
        \includegraphics[width=0.245\textwidth]{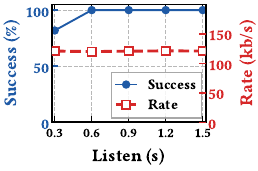}%
    }\hfill
    \subcaptionbox{Link hold and recovery\label{fig:eval_sync.4}}{%
        \includegraphics[width=0.245\textwidth]{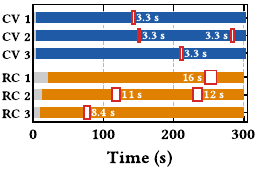}%
    }
    \vspace{-4mm}
    \caption{Synchronization of \sysname (CV) and RadarCom (RC).}
    \label{fig:eval_sync}
    \vspace{-3mm}
\end{figure*}%

\parab{Mobility.} We then let the RX drive from \SI{60}{\meter} toward the TX at \SIrange{4}{20}{\kilo\meter/\hour}. As shown in Fig.~\ref{fig:eval_mobile.1}, \sysname keeps an effective rate of $114$--$116$\,kb/s at every speed, close to the $121$\,kb/s when parked at \SI{60}{\meter}, while RadarCom maintains a rate of $3.42$--$3.68$\,kb/s. Specifically, the \ac{FSK} \ac{SER} stays below $0.1$\,\%, while the \ac{PSK} \ac{SER} rises to $7$--$9.5$\,\%, since the approach slowly moves the true ramp offset away from $\tau^{*}$, at which $\gamma[d]$ is calibrated (\S\ref{sec:design:calib}). Meanwhile, the TX tracks the approaching RX vehicle and measures its velocity with an \ac{MAE} of $0.10$--$0.22$\,m/s against the rate of change of its range, the same as its REF frames, while detecting the rest of the scene with a median F1 score of $0.98$--$1.00$ (Fig.~\ref{fig:eval_mobile.2}). In contrast, although RadarCom detects the scene with an F1 score of $0.85$--$1.00$, its long chirps limit its unambiguous velocity to \SI{1.3}{\meter/\second}. As a result, $70$--$100$\,\% of its frames alias from \SI{8}{\kilo\meter/\hour} on, and its velocity error grows to $2.0$--$2.9$\,m/s, which corrupts downstream tracking and collision-avoidance decisions.

\vspace{-2mm}   %
\subsection{Synchronization}
\label{sec:eval:sync}
The results above rely on the synchronization module. We thus examine how reliably and how fast it locks, and how long the link holds.

\parab{Sync success and time.} As shown in Fig.~\ref{fig:eval_sync.1}, with the RX parked at \SI{20}{\meter}, \sysname synchronizes with a median sync time of \SI{5.05}{\second}, and every attempt is achieved within \SI{5.19}{\second}. In comparison, RadarCom synchronizes in a median of \SI{15.9}{\second}, since it waits for its reference chirps to fall into its listening window. From \SI{10}{\meter} to \SI{60}{\meter}, \sysname keeps a success rate of $100$\,\% and a sync time of \SIrange{5.06}{5.13}{\second}, while RadarCom needs \SIrange{9.3}{23.6}{\second}.

\parab{Listening time.} We then vary the listening time $T_{\mathrm{listen}}$ of the coarse frame alignment from \SI{0.3}{\second} to \SI{1.5}{\second}. As shown in Figs.~\ref{fig:eval_sync.2} and~\ref{fig:eval_sync.3}, a longer listening time reduces the standard error of the drift fit from $132$ to $27$\,ns per frame. It also lowers the switch error, which is the offset between the first communication chirp and its target, from $21$\,ns to $13$--$17$\,ns on the ``switch'' curve in Fig.~\ref{fig:eval_sync.2}, remaining below \SI{50}{\nano\second} in every run. As a result, the sync success rate rises from $82$\,\% at \SI{0.3}{\second} to $100$\,\% from \SI{0.6}{\second} onward. Once linked, the residual chirp offset has a root mean square of $3.0$--$3.3$\,ns, and the effective rate stays at $120$--$121$\,kb/s for every setting.%

\parab{Link hold and recovery.} We further let both systems hold the link for \SI{5}{\minute} with both vehicles parked, where a lost link is re-synchronized and the run continues. As shown in Fig.~\ref{fig:eval_sync.4} (one run per row), \sysname maintains the link for a median of \SI{145}{\second} with $4$ link losses across three runs, compared with \SI{104}{\second} and $4$ losses for RadarCom. A loss of \sysname occurs when the residual drift walks the TX frame out of the RX margin. After a loss, \sysname re-locks within \SI{3.3}{\second}, since the confirmation runs only once per boot, while RadarCom needs \SIrange{8.4}{16.4}{\second}.

\vspace{-2mm}   %
\subsection{Ablation Study of Demodulator}
\label{sec:eval:ablation}
To verify that every demodulator module is necessary, we conduct a leave-one-out ablation on pure 8-\ac{PSK}, pure 64-\ac{FSK}, and the default joint 8-\ac{PSK} 64-\ac{FSK} captured at \SI{20}{\meter}. \tabref{tab:ablation} lists the \ac{SER} of each modulation when one module is removed at a time. Phase recovery is indispensable whenever \ac{PSK} symbols are present. Without it, clock drift rotates the phase across multiple turns per chirp, driving the \ac{PSK} \ac{SER} to random guessing ($87.5$\,\%). For pure 8-\ac{PSK}, calibration and refinement reduce the \ac{SER} from $4.01$\,\% to $0.74$\,\%, whereas beat tracking adds no gain since a per-chirp peak search already locates each single tone. Conversely, pure 64-\ac{FSK} relies solely on beat tracking. Without it, the drifting beat crosses fixed slot bins and raises the \ac{FSK} \ac{SER} from $0.00$\,\% to $63.1$\,\%, while the two phase-only modules leave \ac{FSK} decisions unchanged. Under joint modulation, however, removing any module raises the joint \ac{SER} from $1.39$\,\% to over $80$\,\%. Without beat tracking, \ac{FSK} decoding falls back to a fixed bin map and fails at $69.4$\,\% \ac{SER}. These errors subtract the wrong phase debt and slot constant, pushing the \ac{PSK} \ac{SER} to $74.0$\,\% and the joint \ac{SER} to $82.9$\,\%. Without calibration and refinement, the uncompensated slot constant $\gamma[d]$ rotates \ac{PSK} symbols differently per slot. Consequently, the joint \ac{SER} reaches $87.1$\,\% even though every \ac{FSK} symbol decodes cleanly. Thus, each module targets a distinct impairment, and joint demodulation requires all three.%
\begin{table}[t]
\footnotesize
\centering
\vspace{-1pt}
\caption{Leave-one-out ablation of the demodulator}
\label{tab:ablation}
\vspace{-3mm}   %
\setlength{\tabcolsep}{2.6pt}
\setlength{\aboverulesep}{0.2ex}\setlength{\belowrulesep}{0.35ex}\renewcommand{\arraystretch}{0.95}
\begin{tabular}{@{}lccccc@{}}
\toprule
\textbf{\ac{SER} (\%)} & \textbf{8-\ac{PSK}} & \textbf{64-\ac{FSK}} & \multicolumn{3}{c}{\textbf{8-\ac{PSK} 64-\ac{FSK}}} \\
\cmidrule(lr){2-2}\cmidrule(lr){3-3}\cmidrule(l){4-6}
\textbf{Demodulator} & \textbf{\ac{PSK}} & \textbf{\ac{FSK}} & \textbf{\ac{PSK}} & \textbf{\ac{FSK}} & \textbf{Joint} \\
\midrule
Full & $0.74$ & $0.00$ & $1.39$ & $0.00$ & $1.39$ \\
$-$ beat tracking & $0.74$ & $63.1$ & $74.0$ & $69.4$ & $82.9$ \\
$-$ phase recovery & $87.5$ & $0.00$ & $87.5$ & $0.00$ & $87.5$ \\
$-$ calib. \& refinement & $4.01$ & $0.00$ & $87.1$ & $0.00$ & $87.1$ \\
\bottomrule
\end{tabular}
\vspace{-3mm}   %
\end{table}

\vspace{-3mm}   %
\section{Discussion and Limitations}
\label{sec:limits}
\noindent\textbf{Multiple radars.} We evaluated a single TX-RX pair operating in half-duplex. On real roads, many vehicles and \acp{RSU} share the same band, so their signals can interfere with each other's communication and sensing. Supporting two-way links and multiple radars requires medium access and interference management, which we leave to future work.

\noindent\textbf{Mobility.} We tested \sysname at up to $60$\,m and $20$\,km/h in a parking lot. Higher speeds, longer ranges, blockage, and dense multipath in real traffic will cause more frequent link drops and require faster re-synchronization~\cite{11241071}, which requires a higher stability of \sysname under more diverse road scenarios.

\noindent\textbf{Security.} Because \sysname broadcasts over the air, any nearby radar using the same chirp profile can eavesdrop on the data or inject fake symbols~\cite{shui2025analysisdetectionrisbasedspoofing}. In addition, an eavesdropper can exploit the transmitted chirps for passive sensing to infer the TX's motion or surrounding targets~\cite{temiz2026communicationsecuritysensingprivacy}. Adding physical-layer authentication and encryption, \eg by scrambling the symbol mapping with a shared secret, is an important direction for future work.

\vspace{-3.5mm}   %
\section{Related Work}
\label{sec:related}
Existing \ac{ISAC} prototypes can be grouped into two categories. Communication-centric works add sensing to communication platforms, such as \ac{OFDM} waveforms on wideband \acp{SDR} and FPGAs with \ac{mmWave} front-ends~\cite{10742122,10233570,11192540,10345495}, \mbox{requiring} bulky and costly hardware impractical for vehicles and \acp{RSU}. Radar-centric works instead embed data into \ac{FMCW} radar waveforms~\cite{8628364,10289278,9562263,10149620,11125281,temiz2026fmcwbasedintegratedsensingcommunication,temiz2026communicationsecuritysensingprivacy}. However, most remain proof-of-concept systems using simple \ac{FSK} or index modulation~\cite{8628364,9562263}, wired trigger cables~\cite{10149620}, or cabled links rather than \ac{OTA} channels~\cite{temiz2026fmcwbasedintegratedsensingcommunication}. Recently, RadarCom~\cite{wei2026radarcom} exploits inter-radar interference on \ac{COTS} radars without extra hardware, but modulates only frequency and reaches at most $5.56$\,kb/s. In contrast, \sysname requires only software updates on existing \ac{COTS} radars, synchronizes independent radars within nanoseconds, and modulates both \ac{PSK} and \ac{FSK} symbols on every chirp, achieving an end-to-end rate of $123$\,kb/s.

Another line of work pairs \ac{mmWave} radars with backscatter tags for \ac{ISAC}. In these systems, a radar transmits \ac{FMCW} chirps and receives both environmental reflections and data-modulated echoes from nearby backscatter tags. One-way designs use tags to send information back to the radar, such as smart road signs that report their identity~\cite{10.1145/3774906.3800464}, multiple tags sharing the channel concurrently~\cite{10.1145/3795866.3796687}, tags that respond only in specific directions~\cite{10.1145/3795866.3796675}, or tag-assisted authentication that prevents radar spoofing~\cite{10.1145/3711875.3729155}. Two-way designs further add a downlink from the radar to the tags~\cite{10.1145/3651890.3672226, 10.1145/3745756.3809231, 10.1145/3603269.3604873}. However, these systems only exchange low-rate data between a radar and stationary or attached tags. In contrast, \sysname enables direct, peer-to-peer communication between active \ac{COTS} radars while sensing and requires no external backscatter tags or infrastructure.
\vspace{-3mm}   %
\section{Conclusion}
\label{sec:concl}
In this paper, we have presented \sysname, which turns \ac{COTS} automotive radars into fast \ac{ISAC} links by encoding joint \ac{PSK} and \ac{FSK} symbols on every \ac{FMCW} chirp. \sysname aligns two independent radars without wires or \ac{GNSS} through a two-phase synchronization. It then removes the frequency and phase offsets caused by the independent clocks and the hardware with a hierarchical frame structure and a multi-stage demodulator. In \ac{OTA} experiments with two TI AWR2243 radars, \sysname locks within $5.1$\,s, keeps the chirp timing offset within $20$\,ns, and achieves an end-to-end rate of $123$\,kb/s. Meanwhile, the TX still senses with a detection F1 score of $90.5$\,\%, only $5.4$ percentage points lower than unmodulated \ac{FMCW} frames.

\newpage
\balance
\bibliographystyle{abbrvnat}
\bibliography{references.bib}

\begin{thebibliography}{33}
\providecommand{\natexlab}[1]{#1}
\providecommand{\url}[1]{\texttt{#1}}
\expandafter\ifx\csname urlstyle\endcsname\relax
  \providecommand{\doi}[1]{doi: #1}\else
  \providecommand{\doi}{doi: \begingroup \urlstyle{rm}\Url}\fi

\bibitem[Caillot et~al.(2022)Caillot, Ouerghi, Vasseur, Boutteau, and
  Dupuis]{9732063}
A.~Caillot, S.~Ouerghi, P.~Vasseur, R.~Boutteau, and Y.~Dupuis.
\newblock Survey on cooperative perception in an automotive context.
\newblock \emph{IEEE Transactions on Intelligent Transportation Systems},
  23\penalty0 (9):\penalty0 14204--14223, 2022.
\newblock \doi{10.1109/TITS.2022.3153815}.

\bibitem[Choi et~al.(2016)Choi, Va, Gonzalez-Prelcic, Daniels, Bhat, and
  Heath]{7786130}
J.~Choi, V.~Va, N.~Gonzalez-Prelcic, R.~Daniels, C.~R. Bhat, and R.~W. Heath.
\newblock Millimeter-wave vehicular communication to support massive automotive
  sensing.
\newblock \emph{IEEE Communications Magazine}, 54\penalty0 (12):\penalty0
  160--167, December 2016.
\newblock ISSN 1558-1896.
\newblock \doi{10.1109/MCOM.2016.1600071CM}.

\bibitem[Creß et~al.(2024)Creß, Bing, and Knoll]{10375912}
C.~Creß, Z.~Bing, and A.~C. Knoll.
\newblock Intelligent transportation systems using roadside infrastructure: A
  literature survey.
\newblock \emph{IEEE Transactions on Intelligent Transportation Systems},
  25\penalty0 (7):\penalty0 6309--6327, 2024.
\newblock \doi{10.1109/TITS.2023.3343434}.

\bibitem[Ding et~al.(2026)Ding, Jin, Wang, Chen, Fan, Shen, Su, Tian, Kong, and
  Chen]{10.1145/3795866.3796675}
R.~Ding, H.~Jin, R.~Wang, Z.~Chen, G.~Fan, F.~Shen, L.~Su, X.~Tian, L.~Kong,
  and G.~Chen.
\newblock Spatially selective radar backscatter communication.
\newblock In \emph{Proceedings of the 32nd Annual International Conference on
  Mobile Computing and Networking}, MobiCom '26, page 53–67, New York, NY,
  USA, 2026. Association for Computing Machinery.
\newblock ISBN 9798400725050.
\newblock \doi{10.1145/3795866.3796675}.
\newblock URL \url{https://doi.org/10.1145/3795866.3796675}.

\bibitem[Du et~al.(2025)Du, Liu, Li, Yuan, Cui, Zhang, Masouros, and
  Ai]{10944644}
Z.~Du, F.~Liu, Y.~Li, W.~Yuan, Y.~Cui, Z.~Zhang, C.~Masouros, and B.~Ai.
\newblock Toward isac-empowered vehicular networks: Framework, advances, and
  opportunities.
\newblock \emph{IEEE Wireless Communications}, 32\penalty0 (2):\penalty0
  222--229, 2025.
\newblock \doi{10.1109/MWC.002.2300496}.

\bibitem[Faghih-Naini et~al.(2023)Faghih-Naini, Peters, Kurin, Reissland, and
  Weigel]{10289278}
S.~Faghih-Naini, S.~Peters, T.~Kurin, T.~Reissland, and R.~Weigel.
\newblock Design and evaluation of a joint communication and sensing system
  using fmcw-radar and fsk in v-band.
\newblock In \emph{2023 20th European Radar Conference (EuRAD)}, pages
  468--471, 2023.
\newblock \doi{10.23919/EuRAD58043.2023.10289278}.

\bibitem[Harisha et~al.(2026)Harisha, Hester, and Eid]{10.1145/3745756.3809231}
S.~Harisha, J.~G.~D. Hester, and A.~Eid.
\newblock Armstrong: A full-duplex backscatter architecture for the mmwave iot.
\newblock In \emph{Proceedings of the 24th Annual International Conference on
  Mobile Systems, Applications and Services}, MobiSys '26, page 681–693, New
  York, NY, USA, 2026. Association for Computing Machinery.
\newblock ISBN 9798400720277.
\newblock \doi{10.1145/3745756.3809231}.
\newblock URL \url{https://doi.org/10.1145/3745756.3809231}.

\bibitem[Huang et~al.(2025)Huang, Liu, Zhou, Nguyen, Rahimi~Azghadi, Xia, Han,
  and Sun]{11144483}
T.~Huang, J.~Liu, X.~Zhou, D.~C. Nguyen, M.~Rahimi~Azghadi, Y.~Xia, Q.-L. Han,
  and S.~Sun.
\newblock Vehicle-to-everything cooperative perception for autonomous driving.
\newblock \emph{Proceedings of the IEEE}, 113\penalty0 (5):\penalty0 443--477,
  2025.
\newblock \doi{10.1109/JPROC.2025.3600903}.

\bibitem[Lee et~al.(2025)Lee, Myung~Shin, Young~Park, and Choi]{11192540}
K.~I. Lee, J.~Myung~Shin, S.~Young~Park, and K.~W. Choi.
\newblock Space-frequency switching mimo-ofdm isac systems: Architecture, radar
  imaging algorithm, and testbed experiments.
\newblock \emph{IEEE Internet of Things Journal}, 12\penalty0 (24):\penalty0
  52942--52963, 2025.
\newblock \doi{10.1109/JIOT.2025.3617471}.

\bibitem[Liu et~al.(2026)Liu, Shi, Jia, Wang, Han, Zhong, Wu, Chen, Qiao, and
  Wang]{11219062}
B.~Liu, H.~Shi, D.~Jia, E.~Wang, W.~Han, K.~Zhong, L.~Wu, S.~Chen, C.~Qiao, and
  J.~Wang.
\newblock Collaborative sensing and communication for intelligent connected
  vehicles: A comprehensive survey.
\newblock \emph{IEEE Communications Surveys \& Tutorials}, 28:\penalty0
  3125--3164, 2026.
\newblock \doi{10.1109/COMST.2025.3626504}.

\bibitem[Liu et~al.(2024)Liu, Hua, Guan, Wang, Zhang, Mao, Zhang, Wu, and
  Jamalipour]{10440160}
R.~Liu, M.~Hua, K.~Guan, X.~Wang, L.~Zhang, T.~Mao, D.~Zhang, Q.~Wu, and
  A.~Jamalipour.
\newblock 6g enabled advanced transportation systems.
\newblock \emph{IEEE Transactions on Intelligent Transportation Systems},
  25\penalty0 (9):\penalty0 10564--10580, 2024.
\newblock \doi{10.1109/TITS.2024.3362515}.

\bibitem[Lu et~al.(2023)Lu, Mazaheri, Rezvani, and
  Abari]{10.1145/3603269.3604873}
H.~Lu, M.~Mazaheri, R.~Rezvani, and O.~Abari.
\newblock A millimeter wave backscatter network for two-way communication and
  localization.
\newblock In \emph{Proceedings of the ACM SIGCOMM 2023 Conference}, ACM SIGCOMM
  '23, page 49–61, New York, NY, USA, 2023. Association for Computing
  Machinery.
\newblock ISBN 9798400702365.
\newblock \doi{10.1145/3603269.3604873}.
\newblock URL \url{https://doi.org/10.1145/3603269.3604873}.

\bibitem[Ma et~al.(2021)Ma, Shlezinger, Huang, Liu, and Eldar]{9562263}
D.~Ma, N.~Shlezinger, T.~Huang, Y.~Liu, and Y.~C. Eldar.
\newblock Frac: Fmcw-based joint radar-communications system via index
  modulation.
\newblock \emph{IEEE Journal of Selected Topics in Signal Processing},
  15\penalty0 (6):\penalty0 1348--1364, 2021.
\newblock \doi{10.1109/JSTSP.2021.3118219}.

\bibitem[Mukhopadhyay et~al.(2026)Mukhopadhyay, Roy-Chowdhury, and
  Qiu]{mukhopadhyaycoopertrim}
S.~Mukhopadhyay, A.~Roy-Chowdhury, and H.~Qiu.
\newblock Coopertrim: Adaptive data selection for uncertainty-aware cooperative
  perception.
\newblock In \emph{The Fourteenth International Conference on Learning
  Representations}, 2026.

\bibitem[Okubo et~al.(2024)Okubo, Jacobs, Wang, Bowers, and
  Soltanaghai]{10.1145/3651890.3672226}
R.~Okubo, L.~Jacobs, J.~Wang, S.~Bowers, and E.~Soltanaghai.
\newblock Integrated two-way radar backscatter communication and sensing with
  low-power iot tags.
\newblock In \emph{Proceedings of the ACM SIGCOMM 2024 Conference}, ACM SIGCOMM
  '24, page 327–339, New York, NY, USA, 2024. Association for Computing
  Machinery.
\newblock ISBN 9798400706141.
\newblock \doi{10.1145/3651890.3672226}.
\newblock URL \url{https://doi.org/10.1145/3651890.3672226}.

\bibitem[Oladimeji et~al.(2023)Oladimeji, Gupta, Kose, Gundogan, Ge, and
  Liang]{s23083880}
D.~Oladimeji, K.~Gupta, N.~A. Kose, K.~Gundogan, L.~Ge, and F.~Liang.
\newblock Smart transportation: An overview of technologies and applications.
\newblock \emph{Sensors}, 23\penalty0 (8), 2023.
\newblock ISSN 1424-8220.
\newblock \doi{10.3390/s23083880}.
\newblock URL \url{https://www.mdpi.com/1424-8220/23/8/3880}.

\bibitem[Ozkaptan et~al.(2024)Ozkaptan, Zhu, Ekici, and Altintas]{10345495}
C.~D. Ozkaptan, H.~Zhu, E.~Ekici, and O.~Altintas.
\newblock A mmwave mimo joint radar-communication testbed with radar-assisted
  precoding.
\newblock \emph{IEEE Transactions on Wireless Communications}, 23\penalty0
  (7):\penalty0 7079--7094, 2024.
\newblock \doi{10.1109/TWC.2023.3337282}.

\bibitem[Qian and Pathak(2025)]{10.1145/3711875.3729155}
K.~Qian and P.~Pathak.
\newblock Toward spoofing-resilient and communication-integrated mmwave radar
  sensing.
\newblock In \emph{Proceedings of the 23rd Annual International Conference on
  Mobile Systems, Applications and Services}, MobiSys '25, page 417–430, New
  York, NY, USA, 2025. Association for Computing Machinery.
\newblock ISBN 9798400714535.
\newblock \doi{10.1145/3711875.3729155}.
\newblock URL \url{https://doi.org/10.1145/3711875.3729155}.

\bibitem[Shui et~al.(2025)Shui, Chou, Saad, and
  Chen]{shui2025analysisdetectionrisbasedspoofing}
T.~Shui, P.-H. Chou, W.~Saad, and M.~Chen.
\newblock Analysis and detection of ris-based spoofing in integrated sensing
  and communication (isac), 2025.
\newblock URL \url{https://arxiv.org/abs/2508.18100}.

\bibitem[Shui et~al.(2026)Shui, Saad, Hu, and Chen]{11241071}
T.~Shui, W.~Saad, Y.~Hu, and M.~Chen.
\newblock Resilient vehicular communications under imperfect channel state
  information.
\newblock \emph{IEEE Transactions on Wireless Communications}, 25:\penalty0
  6442--6459, 2026.
\newblock \doi{10.1109/TWC.2025.3625199}.

\bibitem[Sánchez-Alcántara et~al.(2025)Sánchez-Alcántara, Dios, Lázaro,
  Pinazo, and Lerín]{11125281}
A.~Sánchez-Alcántara, F.~Dios, J.~A. Lázaro, J.~Pinazo, and A.~Lerín.
\newblock Radar-to-radar communication for connected vehicles with commercial
  devices.
\newblock In \emph{2025 25th Anniversary International Conference on
  Transparent Optical Networks (ICTON)}, pages 1--4, 2025.
\newblock \doi{10.1109/ICTON67126.2025.11125281}.

\bibitem[Tang et~al.(2025)Tang, He, Okubo, Panchmia, and
  Soltanaghai]{10.1145/3680207.3723479}
M.~Tang, J.~He, R.~Okubo, D.~Panchmia, and E.~Soltanaghai.
\newblock Chirpeye: Passive sensing and profiling of fmcw radars with a
  resource-constrained tag.
\newblock In \emph{Proceedings of the 31st Annual International Conference on
  Mobile Computing and Networking}, ACM MOBICOM '25, page 360–374, New York,
  NY, USA, 2025. Association for Computing Machinery.
\newblock ISBN 9798400711299.
\newblock \doi{10.1145/3680207.3723479}.
\newblock URL \url{https://doi.org/10.1145/3680207.3723479}.

\bibitem[Temiz and
  Masouros(2026)]{temiz2026communicationsecuritysensingprivacy}
M.~Temiz and C.~Masouros.
\newblock Communication security and sensing privacy in fmcw-based isac through
  signal modulation, 2026.
\newblock URL \url{https://arxiv.org/abs/2605.23429}.

\bibitem[Temiz et~al.(2023)Temiz, Peters, Horne, Ritchie, and
  Masouros]{10149620}
M.~Temiz, N.~J. Peters, C.~Horne, M.~A. Ritchie, and C.~Masouros.
\newblock Radar-centric isac through index modulation: Over-the-air
  experimentation and trade-offs.
\newblock In \emph{2023 IEEE Radar Conference (RadarConf23)}, pages 1--6, 2023.
\newblock \doi{10.1109/RadarConf2351548.2023.10149620}.

\bibitem[Temiz et~al.(2026)Temiz, Horne, Ritchie, and
  Masouros]{temiz2026fmcwbasedintegratedsensingcommunication}
M.~Temiz, C.~Horne, M.~A. Ritchie, and C.~Masouros.
\newblock Fmcw-based integrated sensing and communication system: Design,
  implementation, and experimental measurements, 2026.
\newblock URL \url{https://arxiv.org/abs/2605.23564}.

\bibitem[Wang and Altintas(2018)]{8628364}
C.-H. Wang and O.~Altintas.
\newblock Demo: A joint radar and communication system based on commercially
  available fmcw radar.
\newblock In \emph{2018 IEEE Vehicular Networking Conference (VNC)}, pages
  1--2, 2018.
\newblock \doi{10.1109/VNC.2018.8628364}.

\bibitem[Wei et~al.(2026)Wei, Zhang, Hou, Liao, and Cen]{wei2026radarcom}
Y.~Wei, Y.~Zhang, P.~Hou, Q.~Liao, and N.~Cen.
\newblock Radarcom: Unlocking simultaneous communication and sensing on
  commodity automotive mmwave radars, 2026.
\newblock arXiv:2610.36622.

\bibitem[Xiang et~al.(2023)Xiang, Feng, Xie, Shi, Lu, Lv, Yang, and
  Niu]{10208208}
C.~Xiang, C.~Feng, X.~Xie, B.~Shi, H.~Lu, Y.~Lv, M.~Yang, and Z.~Niu.
\newblock Multi-sensor fusion and cooperative perception for autonomous
  driving: A review.
\newblock \emph{IEEE Intelligent Transportation Systems Magazine}, 15\penalty0
  (5):\penalty0 36--58, 2023.
\newblock \doi{10.1109/MITS.2023.3283864}.

\bibitem[Xu et~al.(2022)Xu, Xiang, Tu, Xia, Yang, and
  Ma]{10.1007/978-3-031-19842-7_7}
R.~Xu, H.~Xiang, Z.~Tu, X.~Xia, M.-H. Yang, and J.~Ma.
\newblock V2x-vit: Vehicle-to-everything cooperative perception with vision
  transformer.
\newblock In S.~Avidan, G.~Brostow, M.~Ciss{\'e}, G.~M. Farinella, and
  T.~Hassner, editors, \emph{Computer Vision -- ECCV 2022}, pages 107--124,
  Cham, 2022. Springer Nature Switzerland.
\newblock ISBN 978-3-031-19842-7.

\bibitem[Yang et~al.(2025)Yang, Que, Du, Liang, Li, Wen, and Jin]{10742122}
J.~Yang, H.~Que, T.~Du, L.~Liang, X.~Li, C.-K. Wen, and S.~Jin.
\newblock Isac prototype system for multi-domain cooperative communication
  networks.
\newblock \emph{IEEE Wireless Communications Letters}, 14\penalty0
  (1):\penalty0 108--112, 2025.
\newblock \doi{10.1109/LWC.2024.3489653}.

\bibitem[Yang et~al.(2026)Yang, Zhong, Li, Deng, Lei, Zhu, Wang, Jin, and
  Tian]{10.1145/3795866.3796687}
Z.~Yang, L.~Zhong, W.~Li, Y.~Deng, J.~Lei, F.~Zhu, B.~Wang, H.~Jin, and
  X.~Tian.
\newblock Ornet: Ofdma-enabled mmwave radar isac networks.
\newblock In \emph{Proceedings of the 32nd Annual International Conference on
  Mobile Computing and Networking}, MobiCom '26, page 250–264, New York, NY,
  USA, 2026. Association for Computing Machinery.
\newblock ISBN 9798400725050.
\newblock \doi{10.1145/3795866.3796687}.
\newblock URL \url{https://doi.org/10.1145/3795866.3796687}.

\bibitem[Zheng et~al.(2026)Zheng, Zhao, and Zhang]{10.1145/3774906.3800464}
K.~Zheng, W.~Zhao, and X.~Zhang.
\newblock Metapolar: A low-cost, passive, mmwave radar-readable metasurface
  road sign.
\newblock In \emph{Proceedings of the 2026 ACM/IEEE International Conference on
  Embedded Artificial Intelligence and Sensing Systems}, SenSys '26, page
  200–213, New York, NY, USA, 2026. Association for Computing Machinery.
\newblock ISBN 9798400723094.
\newblock \doi{10.1145/3774906.3800464}.
\newblock URL \url{https://doi.org/10.1145/3774906.3800464}.

\bibitem[Zhou et~al.(2023)Zhou, Zhang, and Zeng]{10233570}
Z.~Zhou, C.~Zhang, and Y.~Zeng.
\newblock Prototype of real-time integrated sensing and communication with
  millimeter-wave ofdm.
\newblock In \emph{2023 IEEE/CIC International Conference on Communications in
  China (ICCC)}, pages 1--2, 2023.
\newblock \doi{10.1109/ICCC57788.2023.10233570}.

\end{thebibliography}
\end{document}